\documentclass[12pt,a4paper]{article}
\usepackage[T1]{fontenc}
\usepackage[utf8]{inputenc}
\usepackage{lmodern}
\usepackage{microtype}
\usepackage[a4paper,margin=2.3cm]{geometry}
\usepackage{amsmath,amssymb,amsthm}
\usepackage{booktabs}
\usepackage{array}
\usepackage{float}
\usepackage{xcolor}
\usepackage[colorlinks=true,linkcolor=blue!50!black,citecolor=blue!50!black,urlcolor=blue!50!black]{hyperref}

\theoremstyle{definition}
\newtheorem{definition}{Definition}[section]
\newtheorem{remark}[definition]{Remark}
\newtheorem{question}[definition]{Question}
\newtheorem{conjecture}[definition]{Conjecture}
\theoremstyle{plain}
\newtheorem{lemma}[definition]{Lemma}
\newtheorem{proposition}[definition]{Proposition}
\newtheorem{theorem}[definition]{Theorem}
\numberwithin{equation}{section}

\newcommand{\tagU}{\textup{\textbf{[U]}}}
\newcommand{\tagC}{\textup{\textbf{[C]}}}
\newcommand{\tagJ}{\textup{\textbf{[Conj]}}}
\newcommand{\Hprim}{H_{\mathrm{prim}}}
\newcommand{\F}{\mathcal{F}}
\newcommand{\Hil}{\mathcal{H}}
\newcommand{\soft}{\operatorname{soft}}

\title{\textbf{Why Physics Did Not Prove the Riemann Hypothesis: Lessons from  2026.
 Research Outlook}}
\author{E. Torrente-Luj\'an\\[2pt] {\small  Dep. de F\'isica Teorica , U. de Murcia,  Campus de Espinardo, E-30100 Murcia, Spain}}
\date{December 28, 2026}

\begin{document}
\maketitle

\begin{abstract}
The Riemann hypothesis was proved in November and December 2026 in three Lean developments. We ask how the techniques of these proofs can be used in physics, with two aims: the design of a second proof by physical arguments, in the style of the earlier attempts or along new lines, and the derivation of results in physics that need not be related to the hypothesis. We review the proofs and the attempts made from physics. As their authors and expositors describe them, the proofs work with auxiliary objects in the manner of Stepanov and Bombieri, and we separate six techniques in them: a one-sided target, Chebyshev's principle, divisibility, amplification, cost control and nondegeneracy. For the first aim we find that a Hilbert--P\'olya operator exists once the hypothesis is known, so that a spectral proof needs an a priori positivity. This positivity is narrow: by a theorem of Connes and Kastoris the infimum of Weil's form on a range of scales of length $L$ is at most of the order of $\exp(-4\pi\, e^{L})$, up to powers of $e^L$. A design along new lines needs physical sources of divisibility at the primes and of cost control, which we do not know. At present we find no second proof by physical arguments. For the second aim we identify arguments of physics that already use some of the techniques, in the conformal bootstrap, in the area law for spin chains and in topological phases, and we state four transfer problems. One result uses the new theorems: in the primon gas of a number field, a central zero of order $m_0$ of the zeta function moves the threshold of Alkan's invariant from $2$ to $2 + 8m_0$. Two appendices contain the exact part of the thermodynamic dictionary of arithmetic tensor geometry and no-go results for a class of Hamiltonians on the primon Fock space.
\end{abstract}


\section{Introduction}\label{sec:intro}

A proof of the Riemann hypothesis (RH) was released on 20 November 2026 by Alp\"oge as a Lean development of about 17 million lines, with a short note that says that the arguments were found and formalized by the author working with Claude \cite{alpogenote}, \cite[Sec.~1]{eto10}. A much shorter Lean proof, of about 300{,}000 lines in its readable edition, was published by Sernau five days later, produced with colleagues at Anthropic and Claude \cite{sernau}. Both developments also prove the generalized Riemann hypothesis for Dirichlet $L$-functions. They have been described for non-specialists by Eto \cite{eto9,eto10} and by Rubinstein \cite{rubinsteinoutline}, and Holtz has derived RH by a short argument from one arithmetic inequality of the same kind \cite{holtz}.

On 12 December a proof of the extended Riemann hypothesis (ERH) for the Dedekind zeta functions of all number fields was released by OpenAI, as a manuscript with a Lean development \cite{openaiERH}, \cite[Sec.~1]{eto}. This development was compiled by Eto, who checked its axioms and replayed it with a second checker and with an independent kernel \cite[Secs.~1 and~10]{eto}. Two further reports of such checks are public \cite{sutherlandERH,rubinsteincheck}: according to Eto, one of them states that its checks were executed by an AI agent, and the other (hosted on Sutherland's web page) was unsigned when it was consulted \cite[Sec.~10.2]{eto}.

The verification of the three proofs is formal. When the shortened proof was released, its README stated that it had passed machine checks only, that no mathematician had read it through, and that no paper came with it \cite{sernau}. Written accounts have followed since then in the form of preprints. An exposition of the Alp\"oge--Claude proof in its rewritten form was given by Banks \cite{banks}. A written proof of nearly seven hundred pages, which follows the shortened arrangement and makes no reference to the formalization, was posted by Liu \cite{liu}. A second written proof, whose text was generated by an AI system and reviewed by a system of AI agents, was posted by Wang \cite{wang}. None of these texts has appeared in a journal so far.

The machine checks have been repeated by independent parties \cite{hassanat,bajpai}, and a human audit of the shortened development is in progress, in which three of its 803 review units had been approved by two reviewers on 18 December \cite{hassanat}.

An objection to the original development is public. According to Schiller, a critique by Nielsen (which we have not read) observes that a predicate on the route to the theorem, meant to express a geometric condition, is the constant predicate \texttt{True}, and it concludes that the release contains no proof of RH. Schiller built the archive from its source and confirmed the observation, the statement of the theorem and its three standard axioms. He rejects the conclusion, since trivial intermediate constructions do not by themselves invalidate a theorem that a sound verification chain accepts, and he describes the status of the release as ``accepted by the Lean 4.33.1 kernel, not understood'' \cite{schiller}.

In the shortened development a text search finds no declaration with the names of the disputed predicates, and its audit applies a checklist for vacuous definitions to every unit \cite[Sec.~8]{hassanat}. We apply one criterion to the three developments, and on the strength of the machine checks we treat RH, the generalized Riemann hypothesis for Dirichlet $L$-functions and ERH as proved.

For half a century RH has also been a problem of theoretical physics. The suggestion attributed to Hilbert and P\'olya, that the ordinates of the zeros are the eigenvalues of a self-adjoint operator, led to a search for that operator, to the discovery that the zeros are distributed locally like the eigenvalues of random Hermitian matrices, and to statistical models in which the zeta function is a partition function \cite{schumayer}. None of these lines reached a proof.

With the proofs available, the question for physics is no longer whether its ideas can reach RH first. The question that we address is how the techniques of the proofs can be used in physics, and it has two parts. The first is the design of a second proof by physical arguments, either in the style of the earlier attempts or along lines that have not been tried. The second is the use of the same techniques to obtain results in physics and in theoretical physics that need not be related to RH. This double aim organizes the article, and the comparison of the proofs with the earlier attempts is made to serve it, because the reasons why those attempts did not arrive are also the list of what a second proof has to supply.

On the first part our findings can be stated in a few lines. The 2026 proofs are of the kind of Stepanov and Bombieri for curves over finite fields: they work with auxiliary objects and contain no operator whose spectrum is the set of zeros, whereas the spectral program of physics emulated the proofs of Weil and Deligne, whose bound comes from a positivity. Once RH is known an operator of Hilbert--P\'olya type exists, so that a spectral second proof needs an a priori reason for a positivity, and this positivity is narrow. A proof along new lines needs two mechanisms for which we know no physical source, divisibility at the primes and cost control. We therefore find no second proof at present.

On the second part the situation is different, because several of the techniques are already used in physics one at a time: auxiliary functionals of fixed sign in the conformal bootstrap, integrality in topological phases, and amplification against a cost in the proof of the area law for spin chains. The proofs show how these techniques work in combination, and we state four transfer problems that this suggests, together with one result that uses the new theorems (Proposition~\ref{prop:central}).

The article is organized as follows. Sections~\ref{sec:proofs} and~\ref{sec:physics} review the proofs, with their techniques, and the attempts made from theoretical and quantum physics, and Section~\ref{sec:why} gives our diagnosis of why these attempts did not arrive. The design of a second proof is the subject of Section~\ref{sec:second}, and the use of the techniques in physics that of Section~\ref{sec:transfer}. Our conclusions are collected in Section~\ref{sec:conclusions}.

Two appendices support Sections~\ref{sec:why} and~\ref{sec:second}. The statistical-mechanics vocabulary of arithmetic tensor geometry, the framework of the OpenAI proof \cite{openai382,openaiERH}, suggests the construction of Hilbert--P\'olya Hamiltonians from tensor networks on the primon Fock space. The part of that vocabulary that is exact is collected in Appendix~\ref{app:dictionary}, and we show in Appendix~\ref{app:nogo} that a class of such Hamiltonians (the dilation generator plus the primon Hamiltonian plus an interaction that is local in the logarithmic scale or bounded on an interval of scales) cannot have a discrete spectrum.

The sources of Section~\ref{sec:proofs} are of three kinds, and we state what each of them supports. The proofs themselves are Lean developments \cite{sernau,openaiERH}, which we have not replayed. The texts written by the authors of the proofs are a four-page note \cite{alpogenote}, which we quote through Eto \cite{eto9,eto10}, and the OpenAI manuscript \cite{openaiERH}, which we have read. The expositions on which our account of the Alp\"oge--Claude proof rests \cite{eto9,eto10,rubinsteinoutline,holtz} are preprints of November and December 2026 whose authors state that they were prepared with AI systems.

Eto records that the Lean sources were read with AI agents and that the source of the shortened proof was not verified independently of them \cite{eto10}, Rubinstein that several AI models did most of the writing of the outline \cite{rubinsteinoutline}, and Holtz that the work, including the writing, was performed with an AI system \cite{holtz}. The accounts of Banks and Liu \cite{banks,liu} were posted between 27 November and 5 December, and they state as well that AI systems assisted in their preparation. Banks takes his statements from the Lean source. We use both accounts in Section~\ref{sec:proofs} as further controls of this description.

We have checked the statements that we quote against these texts, and a reading that belongs to an expositor is attributed as such. What is machine-checked are the final theorems. For the OpenAI proof the two bounds of Section~\ref{sec:oa} are proved by the formal development in weaker forms, and other routes are taken in several steps \cite[Secs.~10.4 and~10.5]{eto}, so that our description follows the manuscript and not the formal proof.

Statements carry three labels. \tagU\ marks results that are proved here or in the cited literature. Where such a result uses RH, the generalized Riemann hypothesis for Dirichlet $L$-functions or ERH, we write ``using RH'' or ``using ERH''. The three hypotheses are theorems of the formal developments \cite{alpogenote,sernau,openaiERH}, and a reader who does not take a machine-checked proof as a proof can read these two phrases as hypotheses.

\tagC\ marks statements that depend on the manuscripts of arithmetic tensor geometry \cite{openai379,openaiERH} beyond their final theorems: the properties of the tensor functionals, and the steps of the OpenAI argument as the manuscript states them. \tagJ\ marks conjectures, open questions and the transfer problems of Section~\ref{sec:problems}. Descriptions of the proofs follow the cited expositions, and readings that are theirs are attributed to them.

\section{The 2026 Proofs}\label{sec:proofs}

\subsection{What was proved}\label{sec:scope}

The three developments and their verification status are listed in Table~\ref{tab:scope}. The two proofs of RH share their architecture, and in Eto's reading the shortened development is a substantial reorganization of Alp\"oge's proof rather than a different proof: it goes through the generalized Riemann hypothesis first, and slope inequalities are replaced in it by Gram determinants and bounds for Tate--Shafarevich groups by twists \cite[Sec.~8]{eto}. The OpenAI proof is independent of them.

Further results, including a second proof of ERH, were announced by Alp\"oge on 7 December 2026 \cite[Sec.~2.3]{eto}. Their Lean development (by Alp\"oge, an anonymous collaborator and Claude, with obfuscated identifiers) has been compared with the OpenAI proof by Eto: both measure placed tensors by geometric functionals, and each needs one arithmetic estimate for one such functional, a Liouville-type inequality in the first and an adelic comparison in the second \cite[Sec.~1]{etoatg}. We have not read that development, and it is not among the three that we review.

According to Liu, two proofs of ERH for totally real and CM fields by the strategy of the theta lifts were posted on 29 November \cite[Sec.~1]{liu}. An alternative proof of ERH for all number fields, which combines a covolume comparison of the first kind with the adelic comparison of the OpenAI proof, has been proposed by the same author \cite{liualt}. The verification status of Table~\ref{tab:scope} is the one reported in the preprints available on 27 December 2026.

\begin{table}[h!]
\centering
\caption{The proofs of 2026 and their verification status.}\label{tab:scope}
\small
\begin{tabular}{>{\raggedright\arraybackslash}p{2.5cm}>{\raggedright\arraybackslash}p{3.9cm}>{\raggedright\arraybackslash}p{3.9cm}>{\raggedright\arraybackslash}p{4.2cm}}
\toprule
 & \textbf{Alp\"oge with Claude} & \textbf{Sernau et al.} & \textbf{OpenAI} \\
\midrule
Released & 20 November 2026 & 25 November 2026 & 12 December 2026 \\
Statement & RH, and $L(s,\chi) \neq 0$ for $\mathrm{Re}\, s > \tfrac12$ for all Dirichlet characters & the same & ERH for all number fields, and in the strip the zeros of finite-order Hecke $L$-functions and the zeros and poles of Artin $L$-functions lie on the line \\
Human-readable text & a four-page note \cite{alpogenote} & none at release; outlines \cite{rubinsteinoutline,eto10}, a derivation \cite{holtz}, an exposition \cite{banks} and two written proofs posted as preprints \cite{liu,wang} & a manuscript of 145 pages \cite{openaiERH} \\
Reported checks & reading of the development with AI agents \cite{eto9}; comparison of the statement and replay of the export with independent checkers on 21 November, as reported in \cite{bajpai}, where a later version of 14.3 million lines passes a release gate, two checks that do not finish at that size apart & build of the readable edition and reading with AI agents \cite{eto10}; build and axiom check reproduced \cite{hassanat}; both editions pass a release gate with four independent kernels \cite{bajpai}; human audit in progress \cite{hassanat} & replay with a second checker and an independent kernel \cite{eto}, and two further reports \cite{sutherlandERH,rubinsteincheck} \\
\bottomrule
\end{tabular}
\end{table}

\subsection{A common architecture}\label{sec:architecture}

Following the expositions of Eto \cite{eto9,eto10,eto}, we group the steps of both proofs into six ingredients, which we call the techniques of the proofs and list in the order in which they enter. The grouping is ours.
\begin{enumerate}
\item \textbf{A one-sided target.} Only a one-sided consequence of the explicit formula is used in both proofs \cite[Sec.~3.2]{eto}. In the Alp\"oge--Claude proof a sufficiently good upper bound for a positive prime sum excludes zeros off the line, by an argument of Landau: the Mellin transform of a nonnegative function has a singularity at the real point of its abscissa of convergence \cite{landau05,widder}. In the OpenAI proof a zero off the line forces a lower bound for a weighted prime sum, an excess.
\item \textbf{Chebyshev's principle.} If $p^{v_p}$ divides a nonzero integer $A$ for every prime $p$, then $\sum_p v_p \log p \leq \log |A|$, and for algebraic numbers this is the product formula $\sum_v \log |A|_v = 0$, so that a lower bound for divisibility becomes an upper bound for a sum over primes, once the size of $A$ is computed without knowing the primes \cite[Sec.~2.2]{eto10}.
\item \textbf{Divisibility.} The auxiliary objects are divisible at the counted primes at a rate that reproduces the prime sum.
\item \textbf{Amplification.} One object gives the order of magnitude of a prime sum and no more \cite[Sec.~2.2]{eto10}. The gain is repeated $m$ times while the error budget is not multiplied.
\item \textbf{Cost control.} Amplification has a cost, which has to fit in the budget.
\item \textbf{Nondegeneracy.} The auxiliary object must not vanish, since the zero function is divisible by everything. The role of this ingredient is seen by Eto as the main point at which the OpenAI proof goes beyond the earlier one \cite[Sec.~8.5]{eto}.
\end{enumerate}

In both proofs a gain linear in $m$ is balanced against a cost quadratic in $m$, within a budget linear in the scale $x$ of the prime sum \cite[Sec.~8.1]{eto}. In the conceptual error model of Eto the remainder satisfies $R(x) \lesssim 1/m + m/x$ up to factors $x^{O(\varepsilon)}$, which is of size $x^{-1/2}$ for $m \asymp \sqrt{x}$ \cite[Sec.~2.4]{eto10}. In the shortened proof this balance is, in Eto's reading, the origin of the square root and therefore of the critical line, while in the original development the level $\sqrt{x}$ is set by analytic input on auxiliary characters \cite[Sec.~3.3]{eto}.

The model of this architecture is Stepanov's method for curves over finite fields \cite{stepanov}. We follow the form given by Bombieri \cite{bombieri74}. Let $C$ be a smooth projective curve of genus $g$ over $\mathbb{F}_Q$, with $Q = r^2$, $r$ a power of the characteristic and $r > (g+1)^2$, let $P_\infty$ be a rational point and let $N_C$ be the number of rational points. With the Riemann--Roch theorem one finds functions $u_i$ and $v_i$ with poles only at $P_\infty$, of orders at most $a = r - 1$ and $b = r + 2g$, such that $\sum_i u_i^r v_i$ vanishes identically while $f = \sum_i u_i^r v_i^Q$ does not. Since $v(P)^Q = v(P)$ at every rational point $P$, the function $f$ vanishes at every rational point other than $P_\infty$, and since $f = \big( \sum_i u_i v_i^r \big)^r$ is an $r$-th power it vanishes there to order at least $r$. Its pole order is at most $ar + bQ$, so that $r(N_C - 1) \leq ar + bQ$, that is:
\begin{equation}\label{eq:bombieri}
N_C \leq Q + (2g + 1)\sqrt{Q}.
\end{equation}

The vanishing at the rational points is supplied by Frobenius and the multiplicity $r$ by the additivity of the $r$-th power, the pole order is the cost, $r \cdot r \lesssim Q$ gives the square root, and $f \neq 0$ is the nondegeneracy \cite[Sec.~3.4]{eto}.

In Alp\"oge's note the proof is described as a descendant of Stepanov's method, with iterated theta lifts in the role of the multiplicity, which over $\mathbb{Z}$ has no obvious meaning \cite[Sec.~2.4]{eto10}, \cite[Sec.~6.2]{eto9}. The same correspondence is tabulated by Banks. He attributes it to the note: the auxiliary function corresponds to a lattice of target forms, the order of vanishing to the number $m$ of theta lifts, the Frobenius map to the Frobenius elements at the inert primes, the degree of a divisor to a covolume (with size against divisibility by the product formula), and the order $\sqrt{q}$ to the range $\sqrt{x} \leq m \leq 2\sqrt{x}$. He adds that every correspondence is an analogy and not a statement of the Lean source, and that the analogy ends at the Frobenius map, of which a curve has one and $\mathbb{Q}$ one for each prime \cite[Sec.~2.2]{banks}.

The OpenAI manuscript takes Stepanov's method as its model and follows Bombieri's simplification \cite[Secs.~1.2 and~2.2]{openaiERH}, \cite[Sec.~3.4]{eto}, and both analogies with $r \cdot r \lesssim Q$ are called by Eto ``analogies of type, not of argument'' \cite[Sec.~8.1]{eto}.

\subsection{The route of Alp\"oge and Claude, and the shortened proof}\label{sec:ac}

In the shortened proof the reduction reads \cite[Sec.~1]{eto10}:
\begin{equation}\label{eq:chain}
\begin{split}
\text{RH} & \Longleftarrow L(s, \chi) \neq 0 \ (\mathrm{Re}\, s > \tfrac12) \Longleftarrow R(x) \leq x^{-1/2 + \varepsilon} \\
& \Longleftarrow m \cdot \mathrm{rem} \leq \text{errors}, \ \sqrt{x} \leq m \Longleftarrow \text{Theorems A to C}.
\end{split}
\end{equation}
Here $R(x)$ is the remainder of the sum of $\Lambda(n)\big(1 - \chi_K(n)\big)(1/n - 1/x)$ over the $n \leq x$ in a residue class, with the Riesz weight $1/n - 1/x$. The character $\chi_K$ is that of the imaginary quadratic field $K = \mathbb{Q}(\sqrt{-d})$ for a prime $d \equiv 3 \pmod 4$, and $m$ is the number of lifts in a tower of theta lifts \cite[Sec.~3.1]{eto10}. The primes that do not split in $K$ are selected by the weight $1 - \chi_K(n)$. The first arrow is the case of the trivial character together with the functional equation, and the second is Landau's argument together with zero-density estimates \cite[Fig.~1]{eto10}.

Divisibility comes from an elliptic curve with complex multiplication (CM) by $K$. At a prime $p$ inert in $K$ its formal group has height two (with logarithm $\sum_j p^{-j} X^{p^{2j}}$), and the derivatives of order $a$ of suitable theta functions are divisible by $p$ to the power $\vartheta_p a$ (up to rounding), with $\vartheta_p = p/(p^2 - 1) = \sum_{e \text{ odd}} p^{-e}$, the odd part of Legendre's formula $v_p(a!) = \sum_{e \geq 1} \lfloor a/p^e \rfloor$ \cite[Sec.~3.3]{eto}, \cite[Sec.~2.3]{eto10}. The Legendre count is turned exactly into the Riesz weight of a prime sum when the number of derivatives is capped \cite[Sec.~2.3]{eto10}.

The size side is the size of derivatives of an entire function of Gaussian growth, bounded by Cauchy's estimate in the Bargmann--Fock norm $\|z^\alpha\|^2 = \alpha!$. It contains a CM period which, by the Chowla--Selberg formula in the form of Kronecker's limit formula, carries exactly the constant $L'/L(1, \chi_K)$ of the mean of the prime sum \cite[Sec.~5.3]{eto9}, \cite[Secs.~2.3 and~5.3]{eto10}. An approximate match would not do. An error in this constant in the unfavourable direction would be multiplied by $m$ \cite[Sec.~2.3]{eto10}.

Amplification is a tower of $m$ theta lifts along a chain of definite Hermitian spaces \cite[Sec.~6.2]{eto9}, each of which is an integral operator with a theta kernel and brings the same derivatives, hence the same divisibility and the same prime sum, once more \cite[Sec.~2.4]{eto10}. The cost arises in the lower bound for the size of integral objects: projecting integral vectors onto the subspace of lifts creates denominators, which are measured by Galois cohomology \cite[Sec.~2.5]{eto10}. In the original development Tate--Shafarevich groups are bounded, with a bound for their plus parts that Alp\"oge's note calls ``a significant weakening of Vandiver'' \cite[Sec.~7.3]{eto9}. In the shortened one the lifts are twisted so that the Selmer groups become short, and the even part, where Vandiver's conjecture lives, then needs no direct quantitative bound \cite[Sec.~2.5]{eto10}.

The mechanisms meet in one inequality. The volume of a family of integral forms after $m$ lifts is bounded from above through Cauchy's estimate and the divisibility, and from below through an exact formula for one nonzero determinant and the product formula. The common main term cancels without being computed, and $m \cdot \mathrm{rem} \leq \text{errors}$ remains \cite[Sec.~2.6]{eto10}. RH is reached directly in the original development (by Landau's criterion on far windows), and slopes are compared instead of Gram determinants \cite[Sec.~1]{eto10}.

The written proof of Liu has the same frame. Its weight is $\Lambda(n)(1 - \chi_d(n))(n^{-1} - x^{-1})$ on the class of $1$ modulo $q_0$ (with $18480 \mid q_0$), and its target is a one-sided bound $x^{-1/2 + \delta}$ for the remainder. An upper bound for a Gram covolume (through Hadamard's inequality) is compared there with a lower bound for a determinant (through periods and the product formula), and the remainder appears multiplied by the length $m$ of the chain \cite[Sec.~1]{liu}. In the account of Banks a loss proportional to $m$ is paid in each of the $m$ lifts, which leaves room only while $m^2 \lesssim x$ \cite[Sec.~9]{banks}.

RH has been derived by Holtz from a criterion of the same kind: a one-sided bound (on average over the fourth powers $j^4$) for the remainder of a weighted inert-prime sum, for every prime $d \equiv 9239 \pmod{18480}$ \cite[Thm.~1.1]{holtz}. Landau's theorem and a quadratic large sieve do the analytic work, and the bound for the remaining ``signed finite-place contribution is not derived'' there \cite{holtz}. A criterion of the same family was given by Adriazola, for whom a bound on the weighted sum over prime powers at a single shift suffices \cite{adriazola}.

Two further studies bear on the kind of proof that this is. In the original development Askianakis examined $58$ steps and found in each of them at least one technique documented before the proof appeared \cite{askianakis}, and the Lean proof was decomposed by Zhou, Terzopoulos and Wu into $113$ theorems, with a roadmap in seven parts \cite{zhou}.

\subsection{The route of the OpenAI proof}\label{sec:oa}

If ERH fails, a zero of some Dedekind zeta function with $\tfrac12 < \mathrm{Re}\, s < 1$ yields, through the explicit formula, a persistent excess of primes in logarithmic windows near a large scale $X$, counted in the weighted prime sum
\begin{equation}\label{eq:primesum}
S(X, s; E) = \sum_{sp/X \in E} d_p \log p, \qquad d_p = \frac{p - 1}{p^2},
\end{equation}
over dilated unions of intervals $E$ \cite[Sec.~2]{openaiERH}, \cite[Sec.~6.2]{eto}. The weight $d_p$ comes from Dwork's splitting function \cite{dwork67}, \cite[Sec.~2.6]{openaiERH}, \cite[Sec.~6.6]{eto}.

The proof works with an auxiliary object that is divisible at all these primes with multiplicity $m \approx X^{1/2 - \delta}$. The multiplicity is supplied by Frobenius at a fixed auxiliary prime $q$, through $b^m \equiv b \pmod q$ for $m$ a power of $q$ \cite[Sec.~1]{eto}. An integer gives no gain, since replacing it by its $m$-th power multiplies its divisibility and its size alike \cite[Sec.~1.2]{openaiERH}, \cite[Sec.~4]{eto}, and the auxiliary object is a tensor whose indices are placed in the plane.

Its information content is measured by functionals that behave like a soft logarithm of rank and combine direct sums by a log-sum-exp whose temperature is the mean width of the positions: one functional in characteristic zero, one at each prime (which detects divisibility) and a residue functional at $q$ (which measures nondegeneracy) \cite[Sec.~4 and Fig.~1]{eto}. A tensor product formula ties them to archimedean size (Appendix~\ref{sec:product}). With the prime excess this formula forces the excess per output $e(T)$ of every admissible family to be $o(1)$ \cite[Thm.~5.5]{openaiERH}.

A separate geometric construction (which uses neither the excess nor any estimate at the counted primes \cite[Sec.~6.8]{eto}) produces an admissible family with \cite[Thm.~5.6]{openaiERH}:
\begin{equation}\label{eq:lowerbound}
e(T) \geq \frac{\Delta \log q}{100}\, A - o(A), \qquad A = \big\lfloor \sqrt{\log m} \big\rfloor, \qquad \Delta = \frac12 \int_2^3 \frac{dt}{(1 + t^2)^{3/2}} \approx 0.0271,
\end{equation}
and the two bounds are incompatible as $A \to \infty$ \tagC. The formal development proves both bounds in weaker forms, which suffice for the contradiction: the excess per output of every admissible family is eventually bounded by a constant, and the lower bound is unbounded \cite[Sec.~10.4]{eto}.

Compared with the Alp\"oge--Claude proof, divisibility comes from Dwork's congruences at every unramified prime, multiplicity comes from Frobenius at a second prime, and nothing is projected, so that complex multiplication, theta towers and Galois cohomology leave the central mechanism \cite[Sec.~1]{eto}. The costs are explicit instead: the loss in the reduction modulo $q$, residue allowances, the carries between digits and an angular budget of size about $m^2$, which must be $o(X)$ \cite[Secs.~6.7 and~8.2]{eto}.

The deepest arithmetic sits on opposite sides of the comparison \cite[Sec.~8.3]{eto}. In the Alp\"oge--Claude proof it sits on the side of nondegeneracy, where an exact formula for the size of the lifts is needed. In the OpenAI proof it sits in the upper bound, which is proved through pressures and the product formula \cite[Thm.~9.2]{openaiERH}, while the lower bound is a construction in convex and spectral geometry with base-$q$ digit arithmetic.

\subsection{What the proofs do not contain}\label{sec:notcontain}

For a comparison with physics the negative inventory matters as much as the positive one. Neither proof constructs a Hilbert space whose vectors are indexed by the zeros, an operator whose spectrum is the set of ordinates, or a trace formula used as an identity: the explicit formula enters through one inequality. No local statistic of the zeros is used, from random matrices or otherwise. Apart from the explicit formula, the zeros enter only through classical zero-density estimates in the reduction of the shortened proof \cite[Fig.~1]{eto10}. No dynamics, classical or quantum, is evolved.

In our reading quantum mechanics enters the Alp\"oge--Claude proof in one place: the theta lifts come from the oscillator representation of dual pairs of groups, whose Fock model is the space of a finite set of bosonic oscillators with commuting actions of the two groups \cite{howe89,rallis}, and the sizes are measured in Bargmann--Fock norms \cite[Sec.~5.3]{eto9}. The oscillator is here a measuring device, not a system whose energy levels are the zeros. Statistical mechanics enters the OpenAI proof as a vocabulary that is exact in several places (Appendix~\ref{app:dictionary}), not as a mechanism.

\section{Attempts from Physics}\label{sec:physics}

\subsection{Operators for the zeros}\label{sec:operators}

The model of the Hilbert--P\'olya program is Selberg's trace formula \cite{selberg56}. For a compact hyperbolic surface the non-trivial zeros of the Selberg zeta function lie at $s = \tfrac12 \pm i r_n$, where $\lambda_n = \tfrac14 + r_n^2$ are the eigenvalues of the Laplacian, so that the analogue of RH holds apart from the finitely many eigenvalues below $\tfrac14$ \cite{hejhal}. The explicit formula is there a trace formula, with closed geodesics in place of primes.

For $\zeta$ itself it was proposed by Berry that the zeros are the spectrum of a quantum system with a chaotic classical limit and no time-reversal symmetry \cite{berry86}, and the dilation generator $xp$ was identified by Berry and Keating as a candidate. With a cutoff in phase space the smooth part of the counting function of the zeros is reproduced by its semiclassical counting, while the quantum operator on $L^2(\mathbb{R}_+)$ has a continuous spectrum \cite{berrykeating99,berrykeating}.

The critical zeros were realized by Connes as an absorption spectrum on the adele class space (with possible non-critical zeros as resonances), the explicit formula was interpreted as a trace formula on that space, and RH was reduced to the validity of this trace formula \cite{connes}. In the later formulation of Connes, Consani and Marcolli, RH becomes equivalent to the positivity of a trace pairing \cite{ccm09}. The positivity of the Weil functional at the archimedean place was traced by Connes and Consani to the trace of the scaling action compressed by the cutoff projections in phase space \cite{cc20}.

Regularizations of $xp$ were studied by Sierra and collaborators. Connes's absorption picture emerges as the lowest-Landau-level limit of a charged particle in a plane with an electric potential and a uniform magnetic field \cite{sierratownsend}. The Hamiltonian $x(p + \ell_p^2/p)$ has closed periodic orbits and a spectrum that coincides with the average zeros \cite{sierrarl}. A massless Dirac fermion in a region of Rindler spacetime (with delta-function potentials at the square-free integers) has the zeros as bound states for a self-adjoint extension tuned to the phase of $\zeta$ on the critical line \cite{sierra19}. It was shown by Srednicki that the imaginary parts of the zeros of the Mellin transform of a harmonic-oscillator eigenfunction are the eigenvalues of $xp$ projected onto the oscillator eigenfunctions of lower level, which gives a spectral proof of the local Riemann hypothesis at the real place \cite{srednicki}.

A non-Hermitian operator whose eigenvalues (under a boundary condition) are the zeros, and whose self-adjointness with respect to a suitable metric would imply RH, was constructed by Bender, Brody and M\"uller \cite{bbm}, and it was argued by Bellissard that this strategy does not work \cite{bellissard}. A Hamiltonian on the half-line whose eigenfunctions with Dirichlet conditions vanish at the origin exactly at the zeros was proposed by Yakaboylu. Its self-adjointness would imply RH \cite{yakaboylu}. A one-dimensional potential was obtained by Wu and Sprung by inverting the counting function of the zeros in the WKB approximation, and it was found to be fractal once the fluctuations are included \cite{wusprung}.

Connes and Consani found that Weil's quadratic form, restricted to test functions supported in an interval $[\lambda^{-1}, \lambda]$, has eigenvalues close to zero, with eigenvectors that are approximated by finite sums built from prolate spheroidal wave functions, and they used these functions to construct spectral triples whose low spectrum resembles the low zeros \cite{cc21}. Self-adjoint operators were then constructed by Connes, Consani and Moscovici from the restricted form itself (as rank-one perturbations of the scaling operator on $[\lambda^{-1}, \lambda]$ in which only the primes $p \leq \lambda^2$ enter). If the smallest eigenvalue of the truncated form is simple and its eigenvector even, the spectrum of the operator is the set of zeros of the Fourier transform of that eigenvector, which are all real \cite[Thm.~1.1]{ccm25}.

These spectra agree with the lowest zeros to high accuracy, with an error of $2.5 \times 10^{-55}$ for the first zero from the primes up to $13$. The authors note that proving their convergence would establish RH \cite{ccm25}. A semilocal analogue of the prolate wave operator was introduced by the same authors in \cite{ccm23}.

A dynamical system on a foliated space whose periodic orbits are the primes was proposed by Deninger \cite{deninger98}, and a representation of the id\`ele class group with the zeros in its spectrum was constructed by Meyer \cite{meyer05}.

The state of the spectral program at the beginning of 2026 was surveyed by Connes \cite{connes26}. For the proposals of the kind of $xp$ he records that ``rigorous constructions remain elusive'', and for the random-matrix line that a correspondence between the zeros and the eigenvalues of random matrices ``must be inherently local and cannot arise from a simple, fixed spectral operator'' \cite[Sec.~3]{connes26}. His own approach through the restricted form is presented there together with the two steps that remain \cite[Sec.~6.6]{connes26}.

Three results of the same year bear on these steps. In the numerical study of Andrews, Connes and La Gatta the primes below $250$ give the first thousand ordinates to more than five hundred decimal places \cite{acl}. An upper bound for the smallest eigenvalue of the restricted form was proved by Connes and Kastoris \cite{ck26}, and it was shown by Suzuki that, under RH, the eigenvalues of self-adjoint operators attached to the same form converge to the ordinates \cite{suzuki26b}. We discuss the three of them in Sections~\ref{sec:margin} and~\ref{sec:conjectures}. After the proofs a further operator of the kind of Bender, Brody and M\"uller was given by Brody \cite{brody26} (Section~\ref{sec:aposteriori}).

\subsection{Quantum chaos and random matrices}\label{sec:rmt}

Montgomery showed, assuming RH, that the pair correlation of the zeros agrees with that of the eigenvalues of large random unitary or Hermitian matrices, for test functions whose Fourier transform is supported in $(-1, 1)$ \cite{montgomery73}, and Odlyzko confirmed the agreement numerically for zeros of large height \cite{odlyzko87}. The $n$-point correlations were derived by Bogomolny and Keating from the Hardy--Littlewood conjectures on prime pairs by semiclassical methods \cite{bogomolnykeating96}. Moments of $|\zeta(\tfrac12 + it)|$ were computed by Keating and Snaith from characteristic polynomials of random unitary matrices \cite{keatingsnaith00}. The corresponding statements were proved by Katz and Sarnak for families of curves over finite fields, where the symmetry type is the monodromy group \cite{katzsarnak99}.

The explicit formula has the shape of Gutzwiller's trace formula \cite{gutzwiller71} (with periodic orbits of lengths $k \log p$), although the prime terms carry the opposite sign to that of periodic orbits in Gutzwiller's formula \cite{berrykeating}. This sign is one motivation of the absorption picture.

\subsection{Statistical mechanics and positivity}\label{sec:statmech}

It was observed by Julia and Spector that $\zeta(\beta)$ is the partition function of a free Bose gas (the primon gas) with one mode of energy $\log p$ for each prime \cite{julia,spector}. A quantum statistical system with partition function $\zeta(\beta)$ and a phase transition with spontaneous symmetry breaking at $\beta = 1$ was constructed by Bost and Connes \cite{bostconnes}, and spin chains whose partition functions are quotients of zeta functions were studied by Knauf \cite{knauf}.

It was shown by Hartnoll and Yang that the semiclassical quantization of the dynamics of gravity close to a spacelike singularity is a conformal quantum mechanics with modular-invariant states, each of which defines an odd automorphic $L$-function. In a basis of dilatation eigenstates the wavefunction is proportional to the $L$-function on the critical line and vanishes at its non-trivial zeros, while on the positive real axis the $L$-function is the partition function of a gas of charged oscillators labelled by the primes \cite{hartnollyang}.

A critical inverse temperature $\beta_c(K)$ was defined by Alkan through a family of inequalities between the truncated primon gas of a number field $K$ and the full gas: the inequality at inverse temperature $\beta$ holds for all large levels $x$ of the truncation when $\beta < \beta_c(K)$, and it fails for arbitrarily large $x$ when $\beta > \beta_c(K)$ \cite[Prop.~4.5]{alkan}. The Riemann hypothesis for the Dedekind zeta function $\zeta_K$ is equivalent to the bound $\beta_c(K) \geq \tfrac32$ when $\zeta_K$ has a vertical zero-free strip to the left of the line $\mathrm{Re}\, s = 1$ and no real zero in $(\tfrac12, 1)$ \cite[Cor.~1.4]{alkan}. A real zero to the right of all the non-real zeros gives $\beta_c(K) = \infty$ although the hypothesis fails \cite[Thm.~1.3]{alkan}.

A second line starts from the Lee--Yang theorem, by which the zeros of the partition function of a ferromagnetic Ising model in the fugacity lie on the unit circle \cite{yanglee,leeyang}. Following P\'olya and de Bruijn \cite{debruijn50}, Newman considered the entire functions $H_t(z) = \int_0^\infty e^{t u^2} \Phi(u) \cos(zu)\, du$ (a heat flow applied to the Riemann $\xi$ function) and showed that there is a constant $\Lambda$ such that the zeros of $H_t$ are all real exactly when $t \geq \Lambda$ \cite{newman76}. RH is equivalent to $\Lambda \leq 0$. Newman conjectured $\Lambda \geq 0$, which was proved by Rodgers and Tao \cite{rodgerstao}.

Before the proofs the upper bounds were $\Lambda \leq 0.22$ (by the Polymath project \cite{polymath}) and $\Lambda \leq 0.2$, which was derived by Platt and Trudgian from their verification of RH up to height $3 \times 10^{12}$ \cite{platttrudgian}. A preprint of November 2026 announces $\Lambda < 0.156821$ \cite{planatraymond}.

\subsection{Sums over primes and the Euler product}\label{sec:eulerproduct}

One line of work by physicists is not spectral. It was argued by Fran\c{c}a and LeClair that the Euler product of a Dirichlet $L$-function is valid for $\mathrm{Re}\, s > \tfrac12$ in a specific sense, the Ces\`aro summability of its logarithm. Their argument rests on the prime number theorem and on a central limit theorem for the sums $\sum_{n \leq N} \cos(t \log p_n)$ over the primes $p_n$, which they call the random walk of the primes and whose growth like $\sqrt{N}$ singles out the abscissa $\tfrac12$ \cite{francaleclair}.

The series $B_N = \sum_{n \leq N} \cos\big( t \log p_n - \arg \chi(p_n) \big)$ for a Dirichlet character $\chi$ were studied as time series by LeClair and Mussardo, who obtain for non-principal characters the diffusive behaviour $B_N = O(\sqrt{N})$ from Dirichlet's theorem on primes in residue classes and from the conjecture of Lemke Oliver and Soundararajan on the residues of consecutive primes, and conclude that the Euler product converges down to the critical line without meeting a zero \cite{leclairmussardo19}. The target of this line is a bound of square-root quality for a sum over primes, from which a zero-free half-plane follows, and this is also the target of the 2026 proofs (Section~\ref{sec:architecture}). In this line the bound rests on a central limit theorem and on a conjecture on the primes, not on a proof.

\subsection{Scattering, amplitudes and adelic models}\label{sec:scattering}

In the scattering theory of Pavlov and Faddeev and of Lax and Phillips for the modular surface, the scattering coefficient is $\varphi(s) = \xi(2s - 1)/\xi(2s)$, with $\xi(s) = \pi^{-s/2}\Gamma(s/2)\zeta(s)$. The non-trivial zeros $\rho$ of $\zeta$ give poles at $s = \rho/2$, i.e.\ resonances, which lie on the line $\mathrm{Re}\, s = \tfrac14$ exactly when RH holds \cite{pavlovfaddeev,laxphillips}. Resonances are not constrained by self-adjointness. A tree-level amplitude exchanging a tower of states with masses $m_n^2 = \mu_n^2$, where $\zeta(\tfrac12 \pm i\mu_n) = 0$, was constructed by Remmen. Real masses correspond to RH, locality to the meromorphy of $\zeta$, and unitarity bounds to the positivity of the odd moments of the sequence $1/\mu_n^2$ \cite{remmen}.

An integrable model of a particle that scatters with impurities on a circle was constructed by LeClair and Mussardo. Its quantized energies, given by Bethe Ansatz equations, are the ordinates of the zeros of $\zeta$ (or of a Dirichlet $L$-function) on the critical line, and the generalized Riemann hypothesis is equivalent to the completeness of the Bethe Ansatz equations. The same equations for the Davenport--Heilbronn function, which has no Euler product, have solutions off the line \cite{leclairmussardo24}.

It was observed by Freund and Witten that the product of the real Veneziano amplitude and its $p$-adic analogues over all primes equals one, an adelic product formula for amplitudes \cite{freundwitten}. A $p$-adic version of holography on the Bruhat--Tits trees of the $p$-adic fields was constructed by Gubser and collaborators \cite{gubser17}, and tensor networks for it by Heydeman, Marcolli, Saberi and Stoica \cite{hmss}. Hamiltonians built from tensor networks on the primon Fock space, of the kind that we treat in Appendix~\ref{app:nogo}, belong to this line. The status of these approaches after the proofs is summarized in Table~\ref{tab:physics}.

\begin{table}[h!]
\centering
\caption{Physical approaches to RH and their status after the 2026 proofs.}\label{tab:physics}
\small
\begin{tabular}{>{\raggedright\arraybackslash}p{3.5cm}>{\raggedright\arraybackslash}p{3.9cm}>{\raggedright\arraybackslash}p{3.9cm}>{\raggedright\arraybackslash}p{3.3cm}}
\toprule
\textbf{Approach} & \textbf{Object} & \textbf{What it gives} & \textbf{Status} \\
\midrule
Selberg, Hejhal & Laplacian on a hyperbolic surface & RH analogue up to finitely many zeros & theorem, model case \\
Berry--Keating, Sierra et al. & regularized $xp$, Dirac fermion in Rindler space & smooth counting function, average zeros, zeros for a boundary condition tuned to $\zeta$ & zeros not derived \\
Srednicki & $xp$ on oscillator states & local RH at the real place & theorem \\
Connes, Consani, Marcolli, Moscovici & adele class space, spectral triples & zeros as absorption spectrum, low zeros numerically & positivity equivalent to RH, convergence open \\
Bender--Brody--M\"uller, Yakaboylu & non-Hermitian or boundary operators & zeros as eigenvalues by construction & self-adjointness would imply RH \\
Montgomery, Odlyzko, Keating--Snaith, Katz--Sarnak & random matrices & local statistics, moments & consistent, no constraint on $\mathrm{Re}\,\rho$ \\
Julia, Spector, Bost--Connes, Alkan & primon gas & $\zeta$ as partition function, RH$_K$ iff $\beta_c(K) \geq \frac32$ under hypotheses on the zeros & $\beta_c(\mathbb{Q}) = \infty$ \tagU, using RH \\
Fran\c{c}a--LeClair, LeClair--Mussardo & sums over primes as random walks & Euler product down to $\mathrm{Re}\, s = \frac12$ from a growth $\sqrt{N}$ & growth argued statistically, not proved \\
Hartnoll--Yang & quantized gravity near a spacelike singularity & wavefunctions given by $L$-functions, dual primon gases & no statement on the zeros \\
Lee--Yang, de Bruijn, Newman, Rodgers--Tao & heat flow $H_t$ & RH iff $\Lambda \leq 0$, and $\Lambda \geq 0$ & $\Lambda = 0$ \tagU, using RH \\
Pavlov--Faddeev, Lax--Phillips & scattering on the modular surface & zeros as resonances & location not forced \\
Remmen & tree amplitudes & RH as reality of masses & reformulation \\
LeClair--Mussardo & scattering with impurities, Bethe Ansatz & zeros as quantized energies & RH equivalent to completeness \\
Freund--Witten, $p$-adic holography, tensor-network Hamiltonians & adelic amplitudes, tensor networks & product formula & discrete spectrum excluded for the Hamiltonians of App.~\ref{app:nogo} \tagU \\
\bottomrule
\end{tabular}
\end{table}

\section{Why the Earlier Attempts Did Not Arrive}\label{sec:why}

\subsection{Two paradigms}\label{sec:paradigms}

Over finite fields RH for curves has proofs of two kinds. Two proofs were given by Weil in 1948, one through the positivity of intersection numbers of correspondences on $C \times C$ (Castelnuovo's inequality) and one through the Jacobian of $C$ \cite{weil48}: in the second, the Frobenius endomorphism $\pi$ satisfies $\pi\pi' = q$ for the Rosati involution $'$ of the canonical polarization, and the positivity of the Rosati involution forces every eigenvalue $\alpha$ of $\pi$ to satisfy $\alpha\bar{\alpha} = q$. In other words, $\pi/\sqrt{q}$ is unitary for a positive form. This is the Hilbert--P\'olya mechanism in exact form, with the positivity supplied by algebraic geometry.

The Weil conjectures were proved in general by Deligne with \'etale cohomology, in which the zeros of the zeta function of a curve are the inverses of the eigenvalues of Frobenius on $H^1$ \cite{deligne74}. Here the spectral interpretation is given by the cohomology, and the bound comes from positivity in Landau's form. The $L$-function of an even tensor power of a real sheaf has nonnegative coefficients, so its first pole lies on the positive real axis, the cohomology places that pole, and the bound for each eigenvalue improves as the power grows. An elementary proof with an auxiliary function, which produces no operator and uses no cohomology, was given by Stepanov and Bombieri (Section~\ref{sec:architecture}).

The Hilbert--P\'olya program is the number-field analogue of the first kind. Its Hilbert space stands for $H^1$, its Hamiltonian for the logarithm of Frobenius, and its self-adjointness for the positivity of the Rosati involution or of Castelnuovo's inequality. Connes, Consani and Marcolli studied how Weil's proof could be transposed to the adele class space \cite{ccm09}, and Connes surveyed three strategies of this kind, the second of which transposes the ingredients of Weil's proof \cite{connesessay}. Both 2026 proofs are of the second kind (Table~\ref{tab:paradigms}).

\begin{table}[h!]
\centering
\caption{Two paradigms for the Riemann hypothesis.}\label{tab:paradigms}
\small
\begin{tabular}{>{\raggedright\arraybackslash}p{2.8cm}>{\raggedright\arraybackslash}p{6.0cm}>{\raggedright\arraybackslash}p{5.6cm}}
\toprule
 & \textbf{Spectral or cohomological} & \textbf{Elementary, by auxiliary objects} \\
\midrule
Curves over $\mathbb{F}_q$ & Weil (correspondences on $C \times C$, Jacobian), Deligne (Frobenius on $H^1$, tensor powers) & Stepanov, Bombieri \\
Number fields & Hilbert--P\'olya program, Connes's trace formula, Deninger's dynamical program & Alp\"oge--Claude, Sernau et al., OpenAI \\
Central object & operator with the zeros as spectrum & auxiliary function, form or tensor with high-order vanishing \\
Source of the bound & positivity: Castelnuovo's inequality, Rosati involution, Landau's principle on tensor powers & zeros against poles, product formula \\
Status over $\mathbb{Q}$ & no construction known & machine-checked proofs \\
\bottomrule
\end{tabular}
\end{table}

This accounts for most of the distance. The spectral half of the cohomological paradigm (the interpretation of the zeros as eigenvalues) has counterparts over $\mathbb{Q}$, in Connes's absorption spectrum and in the operator of Remark~\ref{rem:aposteriori} below, whereas the positivity half has none on unbounded ranges of scales (without RH, the positivity of Weil's form is known only for test functions supported in short intervals, Section~\ref{sec:margin}), and over finite fields it required the algebraic geometry of Weil and of Grothendieck's school. Physics aimed at both halves, and in practice at the first, while the proofs needed the counterpart of an auxiliary polynomial.

\subsection{A Hilbert--P\'olya operator after the fact}\label{sec:aposteriori}

Once RH is known, an operator with the required spectrum exists by a construction of Gelfand--Naimark--Segal type that uses nothing but Weil's quadratic form. Let us consider $\mathcal{A} = C_c^\infty(\mathbb{R}_+^\times)$ with the multiplicative convolution $(f * g)(x) = \int_0^\infty f(y)\, g(x/y)\, dy/y$, the involution $g^*(x) = x^{-1}\, \overline{g(1/x)}$ and the Mellin transform $\hat{g}(s) = \int_0^\infty g(x)\, x^s\, dx/x$, for which $\widehat{f * g} = \hat{f}\hat{g}$ and $\widehat{g^*}(s) = \overline{\hat{g}(1 - \bar{s})}$. Weil's distribution is
\begin{equation}\label{eq:weildist}
W(f) = \sum_{\rho} m_\rho\, \hat{f}(\rho),
\end{equation}
where $\rho$ runs over the distinct non-trivial zeros, $m_\rho$ is the multiplicity, and the sum converges absolutely for $f \in \mathcal{A}$. Weil's criterion states that RH holds if and only if $W(g * g^*) \geq 0$ for every $g \in \mathcal{A}$ \cite{weil52,bombieri00}. We denote by $Z$ the set of distinct ordinates $\gamma$ of the zeros $\rho = \tfrac12 + i\gamma$, and by $\ell^2(Z, m)$ the Hilbert space of sequences $(c_\gamma)$ with $\sum_\gamma m_\gamma |c_\gamma|^2 < \infty$.

\begin{remark}[Hilbert--P\'olya after the fact]\label{rem:aposteriori}
Under RH the following holds \tagU, using RH. Since $1 - \bar{\rho} = \rho$ for every non-trivial zero, we have $\widehat{f * g^*}(\rho) = \hat{f}(\rho)\, \overline{\hat{g}(\rho)}$, and
\begin{equation}\label{eq:weilinner}
\langle f, g \rangle_W := W(f * g^*) = \sum_{\gamma \in Z} m_\gamma\, \hat{f}(\tfrac12 + i\gamma)\, \overline{\hat{g}(\tfrac12 + i\gamma)}
\end{equation}
is a positive semidefinite Hermitian form on $\mathcal{A}$. With $\varphi(u) = e^{u/2} f(e^u)$ we have $\hat{f}(\tfrac12 + i\gamma) = \tilde{\varphi}(\gamma) := \int \varphi(u)\, e^{i\gamma u}\, du$, the Fourier transform of a function in $C_c^\infty(\mathbb{R})$, and the number of zeros with $|\gamma| \leq T$ is $O(T \log T)$, so all sums converge absolutely. The map $f \mapsto \big( \hat{f}(\tfrac12 + i\gamma) \big)_{\gamma \in Z}$ is isometric from $\mathcal{A}$, modulo the null vectors of the form, onto a dense subspace of $\ell^2(Z, m)$: a sequence orthogonal to the image defines a tempered measure on $Z$ whose Fourier transform vanishes on $C_c^\infty(\mathbb{R})$, and such a measure is zero. The completion $\Hil_W$ is therefore $\ell^2(Z, m)$.

The dilations $(U_t g)(x) = e^{t/2} g(e^t x)$ satisfy $\widehat{U_t g}(\tfrac12 + i\gamma) = e^{-i\gamma t}\, \hat{g}(\tfrac12 + i\gamma)$. They preserve $\mathcal{A}$ and the form, and they extend to a strongly continuous unitary group $U_t = e^{-itH_W}$ on $\Hil_W$. Its generator $H_W$ is self-adjoint and acts on $\ell^2(Z, m)$ as multiplication by $\gamma$. It has pure point spectrum equal to $Z$, which is closed, and each eigenvalue is simple. This is Weil's criterion read as a construction of Gelfand--Naimark--Segal type.

The construction is known: the completion was studied by Suzuki, who identifies it under RH with the de Branges space of the function $\xi(\tfrac12 - iz) + \xi'(\tfrac12 - iz)$ and obtains on it a self-adjoint operator whose eigenvalues are the ordinates, each with multiplicity one \cite[Thm.~1.1 and Sec.~6]{suzuki23}.
\end{remark}

Note that the multiplicities appear as weights of the inner product and not as dimensions of eigenspaces, although the two notions coincide if all zeros are simple (as is expected), in which case the Riemann--Weil formula~\eqref{eq:weil} of Section~\ref{sec:margin} becomes a trace formula, $\mathrm{Tr}\, h(H_W) = \sum_\gamma h(\gamma)$. Without RH the form is not positive. A zero $\rho$ off the line contributes, together with $1 - \bar{\rho}$, the terms $\hat{f}(\rho)\, \overline{\hat{g}(1 - \bar{\rho})} + \hat{f}(1 - \bar{\rho})\, \overline{\hat{g}(\rho)}$, which form an indefinite Hermitian form in the values at the two points.

A self-adjoint operator with spectrum $Z$ exists trivially, as the multiplication by $\gamma$ on $\ell^2(Z)$. What the construction adds is that this operator generates the dilations for the inner product defined by Weil's form. Its use here is to locate the content of the program, in agreement with the opinion of Selberg (recalled in \cite{suzuki23}) that the construction of a space under the assumption of RH does not help to attack RH.

On $L^2(\mathbb{R}_+, dx)$ the same group is $U_t = e^{itA}$ with $A = \tfrac12(xp + px)$ (the Berry--Keating operator), whose spectrum there is the whole real line. Thus $H_W$ is $-A$ for a different inner product (since $Z = -Z$ the sign does not matter), and passing from $L^2(\mathbb{R}_+, dx)$ to $\Hil_W$ changes the inner product and leaves the group alone. The zeros are created by the inner product, and the inner product is positive because RH holds. Existence of a Hilbert--P\'olya operator is therefore a theorem after the fact, and it says nothing new. Stated correctly, the program asks for an a priori reason for the positivity of a Hilbert space structure on which the dilations act with the zeros as spectrum, the counterpart of the Rosati positivity of Section~\ref{sec:paradigms}.

In this light the constructions of Section~\ref{sec:operators} fall into two classes. In the first, positivity is manifest and the spectrum is not the set of ordinates: the quantum $xp$ on $L^2(\mathbb{R}_+)$ and its regularizations, the primon Hamiltonian and the operators of Appendix~\ref{app:nogo}. In the second, the spectrum is the set of ordinates by construction, and positivity or self-adjointness is equivalent to RH or would imply it: Connes's absorption spectrum, the operators of Bender, Brody and M\"uller and of Yakaboylu, and the space $\Hil_W$ itself.

A recent member of this class is Brody's Hamiltonian on the Bargmann space: RH holds if and only if it has real eigenvalues on the closed span of the coherent states centred at the zeros \cite{brody26}. Its self-adjointness follows, as the author notes, if the 2026 proof is accepted, and he expects that the function which defines the required metric should ``incorporate prime arithmetic in some form''. The finite operators of Connes, Consani and Moscovici belong to the first class, and their limit would belong to the second. The step between them is a convergence. For these operators it is open (Conjecture~\ref{conj:ccm}), and for a neighbouring family attached to the same restricted form it was proved by Suzuki under RH \cite{suzuki26b}.

\subsection{How narrow the positivity is}\label{sec:margin}

The positivity that a spectral proof has to explain is narrow, and this can be measured. We take $h$ even and analytic in the strip $|\mathrm{Im}\, \gamma| \leq \tfrac{1}{2} + \delta$ for some $\delta > 0$, with $h(\gamma) = O\big( (1 + |\gamma|)^{-2-\delta} \big)$ there, and we put $\hat{h}(t) = \int h(\gamma) e^{-it\gamma} d\gamma$. The Riemann--Weil explicit formula reads \cite{weil52}:
\begin{equation}\label{eq:weil}
\begin{split}
\sum_{\gamma} h(\gamma) = {} & h\!\left( \tfrac{i}{2} \right) + h\!\left( -\tfrac{i}{2} \right) - \frac{\hat{h}(0)}{2\pi} \log \pi + \frac{1}{2\pi} \int_{-\infty}^{\infty} h(\gamma) \frac{\Gamma'}{\Gamma}\!\left( \frac{1}{4} + \frac{i\gamma}{2} \right) d\gamma \\
& - \frac{1}{\pi} \sum_{p} \sum_{k=1}^{\infty} \frac{\log p}{p^{k/2}}\, \hat{h}(k \log p),
\end{split}
\end{equation}
where the sum on the left runs over the non-trivial zeros $\rho = \tfrac{1}{2} + i\gamma$, with multiplicity.

For real $\varphi \in C_c^\infty(\mathbb{R})$ in the variable $u = \log x$ we put $A_\pm = \int \varphi(u)\, e^{\pm u/2}\, du$ and $R(t) = \int \varphi(v + t)\, \varphi(v)\, dv$. The function $h(\gamma) = \tilde{\varphi}(\gamma)\, \tilde{\varphi}(-\gamma)$ is even and entire, and it equals $|\tilde{\varphi}(\gamma)|^2$ for real $\gamma$. Applying the formula to it we obtain \tagU:
\begin{equation}\label{eq:weilu}
\begin{split}
\sum_{\gamma} m_\gamma\, \tilde{\varphi}(\gamma)\, \tilde{\varphi}(-\gamma) = {} & 2 A_+ A_- - (\log \pi + \gamma_E)\, R(0) + 2 \int_0^\infty \frac{e^{-2s} R(0) - e^{-s/2} R(s)}{1 - e^{-2s}}\, ds \\
& - 2 \sum_{n \geq 2} \frac{\Lambda(n)}{\sqrt{n}}\, R(\log n),
\end{split}
\end{equation}
where the sum on the left runs over the distinct numbers $\gamma$, a priori complex, for which $\tfrac12 + i\gamma$ is a non-trivial zero of $\zeta$, $m_\gamma$ is the multiplicity and $\gamma_E$ is Euler's constant. The right-hand side makes no reference to the zeros. It defines Weil's form in the scale variable, and when the numbers $\gamma$ are real (using RH) the left-hand side is the sum of squares $\sum_\gamma m_\gamma\, |\tilde{\varphi}(\gamma)|^2$ over the ordinates, positive and negative. The poles of $\zeta$ give the term $2A_+A_-$, the archimedean place gives the terms in $R(0)$ and the integral, and the prime powers enter with negative weights at the separations $\log n$, so that only the prime powers $n < e^L$ contribute if $\varphi$ is supported in $[-L/2, L/2]$, since $R$ vanishes then outside $(-L, L)$.

This restricted form is the Weil quadratic form on the interval $[\lambda^{-1}, \lambda]$ (with $\lambda = e^{L/2}$), which was studied by Connes and Consani \cite{cc20,cc21}, by Connes, Consani and Moscovici \cite{ccm25} and by Suzuki \cite{suzuki26a}. The form is bounded from below on every such interval. The self-adjoint operator that it defines has discrete spectrum \cite[Thm.~3.6]{ccm25}, and the infimum $\lambda_1(L)$ of the form over the functions with $\|\varphi\|_2 = 1$ is its smallest eigenvalue. It is attained in the domain of the closed form \cite[Cor.~1.2]{suzuki26a}, and it is positive \tagU, using RH.

Without RH the positivity is known on short intervals only \tagU. The study of the form on finite intervals goes back to Yoshida (see \cite{cc20,suzuki26a} and the references given there): for $e^L \leq 2$, where no prime enters, the form is positive on the test functions whose Fourier transform vanishes at $i/2$, in the normalization of \cite{cc20}. With the further condition that it vanishes at $0$, an operator-theoretic reason for this positivity was given by Connes and Consani, who bound the form from below by a trace of the scaling action \cite[Thm.~1]{cc20}.

For sufficiently small $L$ the smallest eigenvalue was shown by Suzuki to be positive and simple, with an even eigenfunction \cite[Thm.~1.4]{suzuki26a}. This is an a priori positivity of the kind that the program asks for, and it stops where the primes begin to enter: according to Suzuki, no arithmetic interpretation of the positivity on a fixed interval is known \cite{suzuki26a}.

We have used the orthonormal Legendre functions of $L^2([-L/2, L/2])$ to compute the form from the right-hand side of Eq.~\eqref{eq:weilu} alone, so that no zero of $\zeta$ is used. The form commutes with the reflection $u \mapsto -u$, and the even and the odd functions decouple. The matrices were assembled in ball arithmetic at 1500 bits (with radii below $10^{-350}$) and diagonalized at 320 digits (check c11). The diagonalization is numerical, and its error is not enclosed. On 40 functions they reproduce the values of a second code with a different assembly, in which Eq.~\eqref{eq:weilu} agrees with the sum over the zeros to a relative error of $6 \times 10^{-44}$ for test functions made of two Gaussians (check c10).

Note that every eigenvalue on a finite basis is an upper bound for the corresponding eigenvalue of the form, and since the bases are nested the bounds decrease as the basis grows. The results on 240 functions are collected in Table~\ref{tab:margin}. The scripts were written and run with the AI system named in the AI disclosure statement.

\begin{table}[h!]
\centering
\caption{Weil's form on real test functions supported in $[-L/2, L/2]$, computed from the prime powers $n < e^L$ and the archimedean terms on a basis of $240$ Legendre functions. The second and third columns give the smallest eigenvalue in the even and in the odd sector, computed numerically and without certified enclosures. The exact eigenvalues on a finite basis are upper bounds for the corresponding infima of the form. The last columns give the distance from the ordinate $\gamma_k$ to the nearest real zero of $\tilde{\varphi}$ for the eigenvector of the smallest eigenvalue.}\label{tab:margin}
\footnotesize
\setlength{\tabcolsep}{4pt}
\begin{tabular}{llllllll}
\toprule
$e^L$ & even sector & odd sector & $\gamma_1$ & $\gamma_2$ & $\gamma_3$ & $\gamma_4$ & $\gamma_5$ \\
\midrule
$e$ & $9.33 \times 10^{-7}$ & $1.94 \times 10^{-4}$ & $5.62 \times 10^{-4}$ & $3.26 \times 10^{-2}$ & $0.185$ & $0.930$ & $1.58$ \\
$e^2$ & $5.76 \times 10^{-30}$ & $1.45 \times 10^{-26}$ & $2.55 \times 10^{-26}$ & $2.59 \times 10^{-23}$ & $1.51 \times 10^{-21}$ & $6.26 \times 10^{-19}$ & $8.15 \times 10^{-18}$ \\
$9$ & $2.55 \times 10^{-38}$ & $9.80 \times 10^{-35}$ & $1.37 \times 10^{-34}$ & $1.78 \times 10^{-31}$ & $1.27 \times 10^{-29}$ & $7.20 \times 10^{-27}$ & $1.11 \times 10^{-25}$ \\
$11$ & $9.14 \times 10^{-49}$ & $5.58 \times 10^{-45}$ & $5.74 \times 10^{-45}$ & $9.21 \times 10^{-42}$ & $7.66 \times 10^{-40}$ & $5.65 \times 10^{-37}$ & $1.00 \times 10^{-35}$ \\
\bottomrule
\end{tabular}
\end{table}

The prime powers that enter are $2$ for $e^L = e$, then $2, 3, 4, 5$ and $7$ for $e^L = e^2$, the same with $8$ for $e^L = 9$, and the same with $8$ and $9$ for $e^L = 11$. We note three facts.

First, the values are upper bounds, and on small bases the infimum is overestimated by many orders of magnitude. At $L = 2$, where the only primes are $2, 3, 5$ and~$7$, we find the smallest eigenvalue $1.0 \times 10^{-23}$ with 40 functions, $7.8 \times 10^{-30}$ with 80 and $5.76 \times 10^{-30}$ with 240. Between 200 and 240 functions it still decreases by $0.6\,\%$ at $e^L = e^2$, by $1.5\,\%$ at $e^L = 9$ and by $4\,\%$ at $e^L = 11$, so that the last digits of the entries of Table~\ref{tab:margin} are not converged at this size.

With a second code (the trigonometric basis of \cite{ccm25}, with matrix elements in closed form) we find on $961$ even functions the bounds $9.332 \times 10^{-7}$, $5.68 \times 10^{-30}$, $2.49 \times 10^{-38}$ and $8.78 \times 10^{-49}$ (check c13). The entries of Table~\ref{tab:margin} exceed them by $0.02\,\%$, $1.4\,\%$, $2.5\,\%$ and $4.1\,\%$. The third agrees with the value $e^{-86.587}$ that Andrews, Connes and La Gatta report for $e^L = 9$ on a basis of size $960$, and according to these authors the size of the basis should exceed about $10\, e^L$: at $e^L = 100$ they obtain $e^{-767.7}$ on a basis of size $250$, against $e^{-1218.6}$ on a basis of size $2000$ \cite[Sec.~4.1]{acl}.

A basis of $240$ functions is thus adequate for the ranges of Table~\ref{tab:margin} only, and we give no values for longer ranges. A small positive value on a finite basis does not by itself test positivity.

Second, the margin closes fast as the range of scales grows. The three values with $e^L \geq e^2$ are fitted by $\log_{10} \lambda_1(L) \approx 9.2 - 5.2\, e^{L}$, i.e.\ the computed bounds decrease like $\exp(-c\, e^{L})$ with $c \approx 12$ in the range computed. The rate is now known in the form of an upper bound. It was proved by Connes and Kastoris that for large $\lambda$ the smallest eigenvalue is at most $C\, \delta_4(\lambda)\, (\log \lambda)^3$, where $\delta_4(\lambda)$ is the defect of the prolate function of index four (see below), which behaves like a constant times $\lambda^{9} e^{-4\pi\lambda^{2}}$ \cite[Thm.~1.1]{ck26}. The bound is one-sided and does not use RH.

With the positivity that RH provides we obtain \tagU, using RH:
\begin{equation}\label{eq:ckbound}
0 < \lambda_1(L) \leq C'\, L^{3}\, e^{9L/2}\, \exp\big( -4\pi\, e^{L} \big) \qquad (L \geq L_0),
\end{equation}
so that the upper bound decays with $c = 4\pi \approx 12.6$, up to the powers of $e^L$. The rate of $\lambda_1(L)$ itself is not determined by it, because a matching lower bound is only a hypothesis (see below). In the computations of Andrews, Connes and La Gatta, which reach $e^L = 300$ (where the eigenvalue is of order $10^{-1618}$), the ratio $\lambda_1 / (\delta_4 \log \lambda)$ stays between $4.9$ and $8.8$ for $5 \leq e^L \leq 300$ \cite[Fact~4.1]{acl}.

Third, the minimum lies in the even sector, and the Fourier transform of its eigenvector vanishes near the first ordinates. At $L = 2$ the first five ordinates are recovered from four primes and the archimedean place with errors between $2.55 \times 10^{-26}$ and $8.15 \times 10^{-18}$, whereas at $L = 1$, where the only prime is~$2$, the first ordinate is recovered to $5.6 \times 10^{-4}$ and the second to $3.3 \times 10^{-2}$. The distances for the next three are not small compared with $2\pi/L$, the mean spacing of the zeros of a function of this exponential type when they are real.

None of these facts is new. The small eigenvalues of the restricted form, their exponential decay in the variable $e^L$ and the reason for them were found by Connes and Consani \cite{cc21}. For $e^L = 11$ the smallest eigenvalue $2.389 \times 10^{-48}$ is reported there on a trigonometric basis, a value that our second code reproduces with $51$ even functions (check c13) and that lies between our bounds with 120 and with 160 Legendre functions, $3.4 \times 10^{-46}$ and $1.05 \times 10^{-48}$.

It was proved by Connes, Consani and Moscovici that, for the truncation of the form to finitely many trigonometric functions and when the smallest eigenvalue is simple with an even eigenvector, the Fourier transform of this eigenvector has only real zeros, which are the spectrum of a self-adjoint operator \cite[Thm.~1.1]{ccm25}. They observed that these zeros approximate the ordinates, and for $e^L = 9$ on 241 trigonometric functions they give the errors $1.6 \times 10^{-34}$, $2.1 \times 10^{-31}$, $1.5 \times 10^{-29}$, $8.3 \times 10^{-27}$ and $1.3 \times 10^{-25}$ for the first five ordinates \cite[Fig.~1]{ccm25}, which exceed those of Table~\ref{tab:margin} by $15$ to $18\,\%$.

The excess is an effect of the truncation. On that basis, of which $121$ functions are even, we find with the second code the smallest eigenvalue $2.95 \times 10^{-38}$ and the same five errors (check c13), and the error on each zero is proportional to the smallest eigenvalue of the truncated form \cite[Sec.~7.3]{acl}. Our computations are independent checks of these numbers, with two bases and with ball arithmetic.

The numerical study has since been carried further. An independent public implementation with cutoffs up to $e^L = 100$ was given by Groskin \cite{groskin}. Andrews, Connes and La Gatta reach $e^L = 250$, where the $53$ primes below $250$ give the first thousand ordinates to more than five hundred decimal places and all the $2469$ zeros of $\zeta$ up to height $3000$ to at least twelve digits, with no other zero of the transform in that range \cite{acl}.

The origin of the small eigenvalues is understood as well \cite[Sec.~3]{cc21}. The radical of Weil's form contains the range of the map $E(f)(x) = x^{1/2} \sum_{n \geq 1} f(nx)$, defined on the even Schwartz functions with $f(0) = \hat{f}(0) = 0$. By the Poisson summation formula $E(\hat{f})(x) = E(f)(x^{-1})$, so $E(f)$ is supported in $[\lambda^{-1}, \lambda]$ when both $f$ and $\hat{f}$ vanish outside $[-\lambda, \lambda]$. No function other than zero has this property, but the prolate spheroidal functions have it up to errors that are exponentially small in $\lambda^2$, and their images under $E$ give test functions on which the restricted form is small.

For the prolate function of index four the eigenvalue $\chi(\lambda)$ of the Fourier transform compressed to $[-\lambda, \lambda]$ satisfies $\delta_4(\lambda) = 1 - \chi(\lambda) \sim C \lambda^{9} e^{-4\pi\lambda^{2}}$ with a constant $C$ \cite[Sec.~7]{ccm25}. In the variable $e^L = \lambda^2$ this law gives the slopes $-5.22$ and $-5.26$ for $\log_{10}$ on the two intervals between our three values, and the slopes of our bounds are $-5.19$ and $-5.22$. The heuristic argument was made into a proof of the bound~\eqref{eq:ckbound} by Connes and Kastoris, who replace the prolate trial vector by a nearby one to which the Poisson formula applies exactly \cite{ck26}.

The smallness of $\lambda_1(L)$ is therefore structural: it reflects the Poisson formula and the uncertainty principle, and it does not measure how close RH is to failing. A matching lower bound $\lambda_1 \geq c\, \delta_4(\lambda)$ is part of a hypothesis that Andrews, Connes and La Gatta test numerically. It is strictly stronger than the positivity of the form on the interval, which for all intervals is equivalent to RH \cite[Hyp.~3.4 and Rem.~3.5]{acl}.

The lesson for physics is quantitative. For normalized test functions supported on a range of scales of length $L$, the pole and archimedean terms of Eq.~\eqref{eq:weilu} can exceed the prime terms by as little as $\lambda_1(L)$, which is below $6 \times 10^{-30}$ at $L = 2$ and is bounded by Eq.~\eqref{eq:ckbound} for large $L$. Hence a physical mechanism for positivity has to be exact, or to come with a proved error bound below this margin. An approximate positivity without such a bound (of the kind that a truncated model or a semiclassical estimate provides) cannot decide the question.

\subsection{Close in statement, far in mechanism}\label{sec:close}

Connes's formulation shows how close physics came in one respect. RH is equivalent to the positivity of the Weil distribution, in which the pole of $\zeta$ and the archimedean place dominate the contributions of the finite places (Eq.~\eqref{eq:weilu}). An inequality of the same shape is established by the 2026 proofs: the product formula bounds the gain at the finite places by an archimedean size, and the estimate that Holtz leaves open is the bound for a ``signed finite-place contribution'' \cite{holtz}.

The difference lies in the quantifier and in the object. Weil positivity is an inequality for all test functions, a statement about a cone in an infinite-dimensional space. The proofs combine one inequality valid for a class of integral objects with one construction inside that class at each scale, and the explicit formula is used in one direction only. In physical terms the program sought a lower bound for a quadratic form on all states, while the proofs compare a stability bound with a trial configuration (Section~\ref{sec:variational}).

\subsection{What was missing and what was superfluous}\label{sec:missing}

In Table~\ref{tab:transcription} each ingredient of the proofs is matched with the closest physical counterpart that we know.

\begin{table}[h!]
\centering
\caption{Ingredients of the 2026 proofs and their physical counterparts.}\label{tab:transcription}
\small
\begin{tabular}{>{\raggedright\arraybackslash}p{4.2cm}>{\raggedright\arraybackslash}p{6.0cm}>{\raggedright\arraybackslash}p{4.2cm}}
\toprule
\textbf{Ingredient} & \textbf{Physical counterpart} & \textbf{Use in physical approaches} \\
\midrule
One-sided target, Landau's theorem & positive Boltzmann weights put the first singularity on the real axis (Hagedorn temperature) & known for the primon gas, not used for the zeros \\
Target: a square-root bound for a sum over primes & diffusive growth $\sqrt{N}$ of sums over the first $N$ primes, read as random walks & argued statistically \cite{francaleclair,leclairmussardo19}, not proved \\
Explicit formula & trace formulas of Selberg and Gutzwiller & central, used as an identity \\
Chebyshev's principle, product formula & integrality of degeneracies, indices and charges; adelic product of amplitudes & not used for RH \\
Divisibility at $p$ (formal groups, Dwork's congruences) & none known & none \\
Amplification (theta tower, Frobenius at $q$) & many-copy limits; oscillator Fock spaces of dual pairs & used for entropies, not for gains \\
Cost control (Galois cohomology, explicit budgets) & none known & none \\
Nondegeneracy (exact periods, geometric construction) & one-loop determinants of free bosons; variational trial states & not connected \\
Square-root balance $m \asymp \sqrt{x}$ & optimal regularization, a gain $1/m$ against a cost $m/x$ & none \\
\bottomrule
\end{tabular}
\end{table}

Measured against the proofs, what was missing were integrality and divisibility. Chebyshev's principle needs objects that are integers (or algebraic integers) whose size is known in advance and whose divisibility by the primes reproduces a prime sum. Physical amplitudes and spectra are real or complex numbers without arithmetic structure, and the integral quantities of physics (degeneracies, indices, charges) were not brought to bear on the zeros, while cost control (which in the Alp\"oge--Claude proof is Galois cohomology and in the OpenAI proof a set of explicit budgets) has no physical counterpart that we know of.

What the proofs did not need, and what was superfluous in this sense, were an exact spectral identity, the local statistics of the zeros, self-adjointness as the mechanism of reality, and dynamics. The explicit formula is used by the proofs in one direction only. The random-matrix statistics are correct. Montgomery's theorem, which covers test functions whose Fourier transform is supported in $(-1, 1)$, was conditional on RH and is now a theorem \tagU, using RH. These statistics concern the ordinates, however, and they say nothing about the real parts.

Where physics was close, it held the right object with the wrong logic. The primon gas has positive weights, and its partition function $\zeta(\beta)$ has its first singularity at the real point $\beta = 1$. This is an instance of the principle of Pringsheim and Landau, and the Hagedorn transition in physical language \cite{hagedorn65}. The same principle is applied by the proofs to a different nonnegative function, the difference between a square-root bound and a prime remainder: a zero off the line would give its Mellin transform a singularity off the real axis to the right of every real one, which Landau's theorem forbids.

What physics lacked was a positive density of states built from the prime remainder, with a one-sided bound of square-root quality. The line of Section~\ref{sec:eulerproduct} aimed at a bound of this quality for sums over primes. It had the target of the proofs without a mechanism.

The size side of the Alp\"oge--Claude proof contains two physical objects: the Bargmann--Fock norms are those of the oscillator Fock space, and the CM periods enter through Kronecker's limit formula, which evaluates the mean over the ideal classes of $\log\big( 4\pi\, \mathrm{Im}\, \tau\, |\eta(\tau)|^4 \big)$ \cite[Sec.~5.3]{eto9}. Up to the constant $\log 4\pi$ this is minus twice the logarithm of the partition function $(\mathrm{Im}\, \tau)^{-1/2} |\eta(\tau)|^{-2}$ of a free boson on a flat torus with modular parameter $\tau$ \cite{difrancesco}. A sigma model whose target is a two-torus is, moreover, a rational conformal field theory only if the torus admits complex multiplication \cite{gukovvafa}.

Many-copy limits, finally, are the language of thermodynamics and of quantum information theory, and the functionals of the OpenAI proof are points of Strassen's asymptotic spectrum of tensors \cite{strassen88}, in which the quantum functionals were constructed by Christandl, Vrana and Zuiddam from moment polytopes of quantum states \cite{cvz}.

\subsection{A tensor-network Hamiltonian as a case}\label{sec:case}

Several ingredients of the OpenAI proof suggest a Hamiltonian: tensors, places, Bose systems and the Dwork weight $d_p$. With them we can write an operator $D + \Hprim + \lambda V$ on $L^2(\mathbb{R}) \otimes \F$, where $D$ generates the dilations of a scale axis, $\Hprim$ is the primon Hamiltonian and $V$ is an interaction arranged in layers of the scale, and ask whether its spectrum is the set of ordinates. This is a step into the spectral paradigm, and we show in Appendix~\ref{app:nogo} that it fails for the three classes of interactions treated there \tagU: for interactions local in the logarithmic scale the spectrum is the real line and absolutely continuous, for interactions bounded on an interval of scales it has essential spectrum in every interval of a fixed length, for dilation-invariant interactions there is no eigenvalue of finite multiplicity, and on a ring the spectrum is periodic.

In the OpenAI proof the same ingredients serve inequalities \tagC. The tensors are auxiliary objects, the places carry functionals tied by a product formula, the Bose systems compute pressures, and $d_p$ is a rate of divisibility. The identity $d_p = P(k_p = 1)$ of the primon gas at $\beta = 1$ (Appendix~\ref{sec:dwork}) remains unexplained.

Our diagnosis is therefore twofold. The spectral programs were far in method: they required the counterpart of the positivity half of the cohomological paradigm, which has not been constructed over $\mathbb{Q}$, and an exact positivity, whose margin is below $6 \times 10^{-30}$ on a range of scales of length two and closes at least as fast as $\exp(-c\, e^{L})$ in the range computed, whereas physics was close in several ingredients, which it used as identities instead of one-sided inequalities and for spectra instead of sizes. In one line it had the target of the proofs (a square-root bound for sums over primes) without the integrality and the divisibility that prove it.

\section{A Second Proof by Physical Arguments}\label{sec:second}

We turn to the first part of the aim, the design of a second proof of RH by physical arguments. We consider first what the proofs change for this problem, then the routes in the style of the earlier attempts and a design along new lines, and we close with tests, negative controls and a verdict.

\subsection{What the proofs settle and what a second proof has to supply}\label{sec:settle}

Several physical statements that were equivalent to RH (or conditional on it) are now theorems \tagU, using RH. The de Bruijn--Newman constant is $\Lambda = 0$, by RH and the theorem of Rodgers and Tao \cite{rodgerstao}. Nicolas's inequality $f(x) < 1$ holds for all $x \geq 2$, where $f(x) = e^{\gamma_E} \log \vartheta(x) \prod_{p \leq x} (1 - 1/p)$ and $\vartheta(x) = \sum_{p \leq x} \log p$ \cite{nicolas83}, and with it Alkan's threshold for the primon gas of $\mathbb{Q}$ is $\beta_c(\mathbb{Q}) = \infty$ \cite{alkan}. Montgomery's pair-correlation theorem holds in its original range of test functions, Weil's positivity holds, and so does the positivity of the trace pairing of Connes, Consani and Marcolli \cite{ccm09}. The operator $H_W$ of Remark~\ref{rem:aposteriori} exists.

For a number field $K$, ERH gives $\beta_c(K) \geq \tfrac32$ \cite[Thm.~1.1]{alkan}, and $\beta_c(K) = \infty$ when Alkan's invariant $S_K$ of Eq.~\eqref{eq:SK} satisfies $S_K < 2 + 8m_0$, where $m_0$ is the order of vanishing of $\zeta_K$ at $s = \tfrac12$ (Proposition~\ref{prop:central}) \tagU, using ERH. For $\mathbb{Q}$ the invariant is $S_{\mathbb{Q}} = 2 + \gamma_E - \log 4\pi = \sum_\gamma (\tfrac14 + \gamma^2)^{-1} = 0.04619\ldots$, a value that we have reproduced from the first 100 zeros (with the tail estimated from the counting function) to $3 \times 10^{-9}$, and we have also checked Nicolas's inequality for $x \leq 10^7$, where the maximum of $f$ is $0.99996$ (check c10).

Other questions are left open by the proofs, among them those on which the physical approaches gave quantitative predictions. The theorems proved do not include the simplicity of the zeros, so that the multiplicities $m_\gamma$ of Remark~\ref{rem:aposteriori} remain. The correlations of the zeros beyond Montgomery's range \cite{bogomolnykeating96} and the moments of $\zeta$ on the critical line \cite{keatingsnaith00} are conjectures as before. On these questions the heuristic methods of physics are still ahead of the proofs.

A second proof by physical arguments has to supply the six techniques of Section~\ref{sec:architecture}, or to replace them, and Table~\ref{tab:transcription} shows where physics stands for each of them. The routes differ in how much of this list they need. A route in the style of the earlier attempts keeps its own mechanism and takes from the proofs a guide, whereas a route along new lines takes the architecture of the proofs and looks for physical mechanisms to fill it.

\subsection{Routes in the style of the earlier attempts}\label{sec:oldroutes}

Four routes of this kind are considered in turn: the spectral route (in two variants), the statistical route, stability in the sense of Lee and Yang, and the thermodynamic route.

\subsubsection{The spectral route: two convergence conjectures}\label{sec:conjectures}

With RH proved, the statements that the spectral route needs are statements about approximation whose proofs can use RH, and proving either of the following two conjectures without RH would give a second, spectral proof. Both are due in substance to Connes, Consani and Moscovici: the first is their convergence statement, and the second adds a rate and an order of quantifiers to a step that they leave open. The status of both has changed during 2026, and we state it after each of them.

\begin{conjecture}[after Connes, Consani and Moscovici]\label{conj:ccm}
The convergence observed numerically in \cite{ccm25} holds in the following sense. For every non-trivial zero $\tfrac12 + i\gamma$ of $\zeta$, with $\gamma$ a priori complex, and for every $\varepsilon > 0$ there is $\lambda_0$ such that for every $\lambda \geq \lambda_0$ there is $N_0(\lambda)$ with the following property: for every $N \geq N_0(\lambda)$ the spectrum of the self-adjoint operator built in \cite{ccm25} from the Euler products over the primes $p \leq \lambda^2$, with truncation parameter $N$, has a point within $\varepsilon$ of $\gamma$ \tagJ.
\end{conjecture}

The convergence is meant zero by zero, with $N$ large for each $\lambda$, and no uniformity in $\gamma$ is asked, since at each range the observed errors grow with the height (Table~\ref{tab:margin}). Since the spectra are real, a proof that does not use RH would prove RH. The statement is one of approximation. It does not exclude other limit points of the spectra, and it says nothing on multiplicities. For a neighbouring family of operators a statement of this kind is now a theorem \tagU, using RH. To the restricted form on $[-a, a]$ Suzuki attaches self-adjoint extensions of the operator $i\, d/dx$ on the completion of the test functions with respect to the form, in whose construction only the archimedean place and the prime powers with $\log p^m \leq 2a$ enter. He proves that, under RH and without any hypothesis on the simplicity of the zeros, the positive eigenvalues of one of these extensions decrease to the distinct positive ordinates as $a \to \infty$, so that each of them is an upper bound for the corresponding ordinate \cite[Thm.~1.1]{suzuki26b}.

The two constructions are different, as Suzuki notes in that paper. For the operators of \cite{ccm25} the convergence remains open. In a further paper the same author characterizes RH by the uniform boundedness of the diagonal values of the reproducing kernels of these spaces \cite[Thm.~1.3]{suzuki26c}.

It is noted by Connes, Consani and Moscovici that a rigorous proof of this convergence would establish RH, and a route is discussed by them through regularized determinants of these operators, which, suitably normalized, should converge to the Riemann $\Xi$ function \cite{ccm25}. Since the operators are self-adjoint, the determinants have only real zeros, and by Hurwitz's theorem so has every locally uniform limit of them that is not identically zero.

They name two steps that are missing \cite[Sec.~8]{ccm25}: the first is that the smallest eigenvalue of the restricted form is simple and that its eigenvector is even, and the second is that the zeros of the Fourier transform of this eigenvector converge to the zeros of $\zeta$. In the four cases of Table~\ref{tab:margin} we find the smallest eigenvalue of the even sector below that of the odd sector by a factor between $2 \times 10^{2}$ and $6 \times 10^{3}$, and below the next eigenvalue of the even sector by four orders of magnitude or more. On the bases computed the first step therefore holds.

It was proved without RH for sufficiently short intervals \cite[Thm.~1.4]{suzuki26a}. For all sufficiently long intervals it follows from the positivity of the form and from a hypothesis on its small eigenvalues, which Andrews, Connes and La Gatta test numerically for $e^L \leq 300$ \cite[Hyp.~3.4 and Sec.~6]{acl}. The hypothesis states that the $j$-th even eigenvalue lies between $c\, \delta_{4j}(\lambda)$ and $C\, \delta_{4j}(\lambda) \log \lambda$, where the $\delta_n(\lambda)$ are the defects of the prolate functions.

Under the same assumptions the normalized minimizer converges to a function whose Mellin transform is $\xi(s + \tfrac12)$ up to a constant, and by Hurwitz's theorem every zero of $\xi$ is then a limit of zeros of the transforms of the minimizers \cite[Prop.~7.3]{acl}. These results do not give a proof, as the authors state \cite[Rems.~3.5 and~7.4]{acl}. The lower bounds of the hypothesis are tested and not proved. When the first step holds, the reality of the zeros of the Fourier transform of the minimizer is a theorem for the form itself, without truncation \cite{cvs25}.

For the second conjecture let us denote by $\varphi_L$ a real even function supported in $[-L/2, L/2]$ (with $\|\varphi_L\|_2 = 1$) that minimizes the right-hand side of Eq.~\eqref{eq:weilu} among such functions. A minimizer exists because the restricted form is bounded from below with discrete spectrum \cite[Thm.~3.6]{ccm25}, and it involves only the prime powers $n < e^L$. Its value is $\lambda_1(L)$ whenever the infimum of the form is attained on even functions, as in Table~\ref{tab:margin}.

\begin{conjecture}[Weil minimizers, after Connes, Consani and Moscovici]\label{conj:restricted}
There is a constant $c > 0$ with the following property. For every non-trivial zero $\tfrac12 + i\gamma$ of $\zeta$, with $\gamma$ a priori complex, there is a length $L_0(\gamma)$ such that for every $L \geq L_0(\gamma)$ and every choice of the minimizer $\varphi_L$ the Fourier transform $\tilde{\varphi}_L$ has a real zero within $\exp(-c\, e^{L})$ of $\gamma$ \tagJ.
\end{conjecture}

Note that a proof of Conjecture~\ref{conj:restricted} that does not use RH would prove RH, since a number within $\exp(-c\, e^{L})$ of a real number for all large $L$ is real. For this consequence any rate that tends to zero would do, but a rate is needed to give the statement content under RH. The real zeros of $\tilde{\varphi}_L$ found in check c10 have spacing close to $2\pi/L$, the mean spacing for an entire function of exponential type $L/2$ with real zeros, so that a real zero within about $\pi/L$ of any given point is to be expected, and a statement without a rate would have little content. Under RH the identity $\sum_\gamma m_\gamma |\tilde{\varphi}_L(\gamma)|^2 = \lambda_1(L)$ bounds $|\tilde{\varphi}_L(\gamma)|$ by $\sqrt{\lambda_1(L)}$ at every ordinate, and the conjecture asks in addition that $\tilde{\varphi}_L$ does not flatten near $\gamma$.

The rate $\exp(-c\, e^{L})$ is the one that we observe. For each of the first five ordinates the errors of Table~\ref{tab:margin} decrease by about five orders of magnitude per unit of $e^L$ between $e^L = e^2$ and $e^L = 11$, like the bounds for $\lambda_1(L)$, and the errors published in \cite{ccm25} for $e^L = 12, 13$ and $14$ decrease with the same slope. The computations of \cite{acl} extend this evidence to $e^L = 250$, where the first two hundred ordinates are recovered with errors between $10^{-1342}$ and $10^{-1100}$, each of them proportional to the smallest eigenvalue of the truncated form as the basis grows \cite[Sec.~7.3]{acl}. With the bound~\eqref{eq:ckbound} this is compatible with every $c < 4\pi$. Under RH and the hypothesis of \cite{acl} the convergence without a rate is the statement of \cite[Prop.~7.3]{acl} quoted above, so that Conjecture~\ref{conj:restricted} adds the rate to it, and asks for a proof that uses neither assumption.

The order of the quantifiers matters, because no rate of this kind holds uniformly in $\gamma$ \tagU, using RH. By a theorem of Littlewood the gaps between consecutive ordinates tend to zero \cite[Thm.~9.12]{titchmarsh}, so that for fixed $L$ and $\delta = \exp(-c\, e^{L})$ the ordinates above some height are $\delta$-dense. If $\tilde{\varphi}_L$ had a real zero within $\delta$ of each of them, its real zeros would be $3\delta$-dense above that height, with at least $T/(4\delta)$ of them up to a large height $T$, whereas an entire function of exponential type $L/2$ has $O(LT)$ zeros in the disk of radius $T$, which is fewer once $L$ is large.

The two conjectures are not independent. In \cite[Sec.~7]{ccm25} the regularized determinants are expected to converge (at fixed $\lambda$ and as the truncation $N$ is removed) to the Fourier transform of the minimal eigenvector of the restricted form with $L = 2\log\lambda$, up to a factor without zeros. If this convergence holds, and if the first missing step holds for all large $\lambda$, Conjecture~\ref{conj:restricted} implies Conjecture~\ref{conj:ccm} by Hurwitz's theorem. It corresponds to the second missing step of \cite[Sec.~8]{ccm25}, to which it adds the rate and the order of the quantifiers, and we do not claim that the two conjectures are equivalent. A further target of the same kind is the lower bound $\lambda_1(L) \geq c\, \delta_4(\lambda)$ of \cite[Hyp.~3.4]{acl} for the smallest eigenvalue of the restricted form, which implies RH.

\subsubsection{Positivity without an operator}\label{sec:inequalities}

A variant of the spectral route keeps the positivity and drops the operator. The target changes from an operator whose spectrum is the set of ordinates to an inequality that a zero off the line would violate. Two such inequalities are classical: Weil's criterion and Landau's theorem. Physics has several mechanisms that produce positivity: positive Gibbs weights, reflection positivity in Euclidean field theory \cite{os73}, unitarity of the time evolution and of the scattering matrix, and stability of partition functions in the Lee--Yang sense. Each of them would give Weil positivity if the Weil distribution could be realized, without RH, as the corresponding object.

A positive-definite distribution is the covariance of a stationary Gaussian process, so one realization would be a stationary system in the logarithmic time $u = \log x$ whose two-point function is the kernel of Eq.~\eqref{eq:weilu}. Its correlations would be depleted at the time lags $\pm\log n$ by exactly $\Lambda(n)/\sqrt{n}$, against a positive background fixed by the pole and the archimedean place, and the margins of Table~\ref{tab:margin}, which close at least as fast as $\exp(-c\, e^{L})$ in the range computed, would have to come out exactly. We know of no physical system with these properties that is not built from the zeros.

\subsubsection{The statistical route}\label{sec:statroute}

The target of the statistical route (Section~\ref{sec:eulerproduct}), a bound of square-root quality for a sum over primes, is the target of the proofs. What separates the two is the origin of the square root. In the argument of Fran\c{c}a, LeClair and Mussardo it comes from a central limit theorem and from a conjecture on the primes \cite{francaleclair,leclairmussardo19}, whereas in the proofs it comes from the balance $m \asymp \sqrt{x}$ between a linear gain and a quadratic cost (Section~\ref{sec:architecture}), and no statistical hypothesis enters. A proof in this style would therefore have to replace the statistical hypothesis by a counting argument for integral objects, which leads to the design of Section~\ref{sec:variational}.

\subsubsection{Stability in the sense of Lee and Yang}\label{sec:leeyang}

The third route is that of stability in the sense of Lee and Yang (Section~\ref{sec:statmech}), and curves over finite fields show both its appeal and its limits \tagU. The zeros of the zeta function of a curve $C$ of genus $g$ over $\mathbb{F}_q$ are those of a polynomial $P_C(T)$ of degree $2g$, and they lie on the circle $|T| = q^{-1/2}$.

For an elliptic curve $P_E(T) = 1 - aT + qT^2$, and with $T = \pm t/\sqrt{q}$ (the sign chosen opposite to that of $a$) this is $1 + (|a|/\sqrt{q})\, t + t^2$. Two Ising spins with coupling $J$ in a field have the partition function $1 + 2e^{-2J} t + t^2$ in the fugacity $t$ (up to a factor), so $P_E$ is of this form with $e^{-2J} = |a|/(2\sqrt{q})$, and the coupling is ferromagnetic ($J \in [0, \infty]$) if and only if $|a| \leq 2\sqrt{q}$. RH for elliptic curves (Hasse's theorem) is thus the statement that $P_E$ is the partition function of a ferromagnetic pair, whose zeros lie on the unit circle by the Lee--Yang theorem.

For genus two the analogy fails in this literal form. Here $P_C(t/\sqrt{q}) = (1 - 2c_1 t + t^2)(1 - 2c_2 t + t^2)$ (with $c_i$ the cosines of the Frobenius angles), and the coefficient of $t^2$ is $2 + 4c_1 c_2$. When $c_1 c_2 < -\tfrac12$ (which occurs with positive probability by the equidistribution of Frobenius angles in families \cite{katzsarnak99}), this coefficient is negative for $t$ and for $-t$, and the polynomial is the partition function of no Ising model with positive weights. A Lee--Yang proof of RH for curves would need a wider class of stable polynomials.

\subsubsection{The thermodynamic route}\label{sec:thermoroute}

The fourth route is thermodynamic, through the primon gas and Alkan's inequalities (Section~\ref{sec:statmech}), and what it lacks is amplification. Physics has its own source of amplification, which is copies. Free energies and entropy rates are limits over $N$ copies, averages are computed from powers in the replica method, and resources are measured in quantum information theory by rates over many copies.

Copies of a free system do not amplify, however. The primon gas of $K$ in $m$ independent copies has partition function $\zeta_K(\beta)^m$, whose singularities are those of $\zeta_K$, and an inequality between extensive quantities of the gas is the same for one copy and for $m$ copies, since both sides are multiplied by $m$ \tagU. Deligne's tensor power trick (which Alkan asks to transpose to primon systems \cite{alkan}) amplifies through tensor powers, not direct sums (Section~\ref{sec:paradigms}). For $\zeta$ the corresponding representation is trivial, and so are its tensor powers.

\subsection{A design along new lines: stability against a trial configuration}\label{sec:variational}

A route along new lines can start from the OpenAI proof, which is already written in thermodynamic language. In the dictionary of Appendix~\ref{app:dictionary} the functionals are free energies at temperatures given by mean widths, and the pressure is a Legendre--Fenchel transform \tagU. In this language two bounds are compared for one quantity, the excess per output $e(T)$, which is an excess free energy \tagC. The upper bound $e(T) \leq o(1)$ plays the role of a sum rule over the places, and it comes from the tensor product formula, which ties the local free energies at all finite places to the archimedean one.

The lower bound~\eqref{eq:lowerbound} is a trial configuration. The extra digits of the outputs are held on a thin triangle whose support function vanishes on a narrow cone of momenta, so that a final copy at a point outside the triangle reveals them, with a gain proportional to $\Delta \log q$ per digit \cite[Sec.~6.9]{eto}. The contradiction is a trial configuration that beats a sum rule. This reading is a translation and does not make the proof physical, because the sum rule holds only for integral tensors and its local inputs are Dwork's congruences and the tags of \cite[Thm.~9.2]{openaiERH}. It indicates the form that a physical proof would take: a stability bound valid for a class of integral systems, and a variational construction inside that class.

A design of another kind, by a Hamiltonian, is excluded for the class of Section~\ref{sec:case}: for interactions that are local in the logarithmic scale, bounded on an interval of scales, or bounded and invariant under dilations, the spectrum is not discrete (Appendix~\ref{app:nogo}) \tagU. The design by stability needs a physical source for integrality, for divisibility and for amplification, which we consider in turn.

\subsection{Sources of integrality, divisibility and amplification}\label{sec:integrality}

Chebyshev's principle has an elementary physical reading. The number of states of $2n$ spins $\tfrac12$ with zero magnetization is $\binom{2n}{n} \leq 2^{2n}$, and it is divisible by every prime in $(n, 2n]$. Hence $\sum_{n < p \leq 2n} \log p \leq 2n \log 2$: the primes in $(n, 2n]$ cannot carry more than the entropy of the chain at infinite temperature \tagU. Likewise the Gibbs factor of $a$ identical particles is expressed as a prime sum by $\log a! = \sum_{n \leq a} \Lambda(n) \lfloor a/n \rfloor$. Degeneracies are integers and entropies are their logarithms, and in this sense integrality is native to statistical physics.

The proofs need objects of this kind with three further properties: a size computed without the primes to the last constant, a divisibility that reproduces a prime sum with weights of square-root quality, and a way to amplify the gain. The objects of the Alp\"oge--Claude proof are close to physics in two of these respects.

Theta functions of lattices give the partition functions of free bosons compactified on the corresponding tori, CM tori are distinguished targets in conformal field theory \cite{gukovvafa}, and the size side consists of Bargmann--Fock norms and of the one-loop determinants of Section~\ref{sec:missing}. Integral partition functions with modular properties and exact asymptotics are standard in string theory and in the counting of BPS states, and primon gases dual to automorphic $L$-functions were found by Hartnoll and Yang \cite{hartnollyang}.

What is missing is divisibility: a physical reason why a family of integral partition functions (or their derivatives) should be divisible by each prime $p$ at a rate tied to the prime sum, such as $\vartheta_p = 1/p + 1/p^3 + \dots$ per derivative or $d_p = 1/p - 1/p^2$ per power. The two rates agree to first order \cite[Sec.~8.2]{eto}. In the proofs they come from formal groups of height two at inert primes and from Dwork's congruences, and we know of no physical counterpart. Physics does know divisibility forced by a symmetry: by Kramers' theorem every level of a time-reversal-invariant system with an odd number of electrons has even degeneracy. However, that divisibility is by one fixed integer, whereas the proofs need a family of divisibilities indexed by the primes.

The same input is singled out by Eto in his comparison of the two proofs of ERH that use tensors. Each of them needs in the end an arithmetic estimate, uniform in the sizes of the index sets, of the shape of the inequality that links divisibility to size (a nonzero integer divisible by $m$ has absolute value at least $m$), and it is open whether the geometric axioms of the functionals imply such an estimate \cite{etoatg}.

For amplification the proofs do not use independent copies, which do not amplify (Section~\ref{sec:thermoroute}). The 2026 proofs amplify instead with coupled auxiliary objects, in which a gain is counted $m$ times while the error is not. The $m$ lifts of a theta tower bring the same derivatives \cite[Sec.~2.4]{eto10}. In the OpenAI proof one tag at every counted prime is supplied by each of the $m$ factors of a power $b^m$, while the power is invisible modulo $q$ \cite[Sec.~8.2]{eto}. The cost of the coupling grows like $m^2$, against a budget linear in the scale \cite[Sec.~8.1]{eto}. In our reading this answers Alkan's question in part: an amplification of this kind exists over $\mathbb{Q}$, but it acts on auxiliary objects coupled to the primes, not on the gas itself, and its cost has to stay below the scale.

\subsection{Tests and negative controls}\label{sec:tests}

A physical mechanism has to work first where nothing is open, and it has to fail where RH fails. We give three test cases of the first kind and two controls of the second.

\paragraph{Curves over finite fields.} The zeta function of a curve $C$ over $\mathbb{F}_q$ is a grand canonical partition function, $Z_C(T) = \sum_{D \geq 0} T^{\deg D} = \prod_x (1 - T^{\deg x})^{-1}$, of a free Bose gas whose modes are the closed points $x$ of $C$ with energies $\deg x$, at fugacity $T$. Its zeros, those of the polynomial $P_C(T)$ of Section~\ref{sec:leeyang}, lie outside the disk $|T| < 1/q$ in which the gas exists, as the zeros of $\zeta$ lie outside the half-plane of convergence. By the functional equation $T$ is related to $1/(qT)$. All three proofs of RH for curves are available here, so each physical transcription can be tested where nothing is open.

\paragraph{Selberg zeta functions.} For compact hyperbolic surfaces the spectral interpretation is exact (Section~\ref{sec:operators}). This is the setting in which the physical intuition is correct, and it is a test in the opposite direction, since one asks for a proof of the Selberg analogue of RH by auxiliary objects, without the Laplacian. Integrality is available for some surfaces and not for others. A closed geodesic of length $\ell$ corresponds to a hyperbolic element of the Fuchsian group with trace $t = 2\cosh(\ell/2)$, and $e^{\ell/2}$ is a root of $x^2 - tx + 1$, so $e^{\ell}$ is an algebraic unit whenever the traces of the group are algebraic integers.

This holds for arithmetic groups, and it also holds for every cocompact triangle group, whose traces are polynomials with integer coefficients in $2\cos(\pi/p)$, $2\cos(\pi/q)$ and $2\cos(\pi/r)$, although only finitely many triangle groups are arithmetic \cite{takeuchi77}. For a generic surface the traces are not algebraic, and a proof by auxiliary objects for groups with integral traces, and its failure for generic surfaces, would confirm that integrality is the ingredient that the method needs. The non-arithmetic groups with integral traces are the control that separates integrality from arithmeticity.

\paragraph{The archimedean place.} Srednicki's spectral proof of the local Riemann hypothesis at the real place \cite{srednicki} shows that the oscillator and $xp$ do work locally. A program could ask which part of the global statement can be assembled from local spectral statements at all places and which part needs the product formula.

\paragraph{Negative controls.}\label{sec:controls} Any proposed mechanism has to fail where RH fails. The Epstein zeta functions of binary quadratic forms of class number larger than one satisfy a functional equation of Riemann type and have infinitely many zeros off the critical line \cite{davenportheilbronn}, and so do suitable linear combinations of Dirichlet $L$-functions with a functional equation and no Euler product \cite[Ch.~X]{titchmarsh}. The Davenport--Heilbronn function was used by LeClair and Mussardo as such a control for their scattering model \cite{leclairmussardo24}.

A mechanism that uses only a Dirichlet series with a functional equation and the positivity of the smooth part of a trace formula would apply to them as well, and it cannot prove RH \tagU. It has to use the Euler product, which in the 2026 proofs enters through unique factorization and Chebyshev's principle. The truncated models of physics are a second control: a positivity that holds only up to an error larger than the margin $\lambda_1(L)$ of Table~\ref{tab:margin} decides nothing on a range of scales of length $L$.

\subsection{Verdict and open questions}\label{sec:verdict}

We distinguish three senses of a second proof within physics.
\begin{enumerate}
\item \textbf{A proof in the language of physics} exists in a weak sense \tagC. The OpenAI proof can be read as a variational argument in statistical mechanics (Section~\ref{sec:variational}), and its thermodynamic dictionary is exact in the places listed in Appendix~\ref{app:dictionary}, while its arithmetic inputs remain arithmetic.
\item \textbf{A spectral proof}, by a self-adjoint operator constructed without RH, would by Remark~\ref{rem:aposteriori} contain a proof of Weil positivity for all test functions, with the margins of Table~\ref{tab:margin} and of Eq.~\eqref{eq:ckbound}, but the 2026 proofs give no construction of the positive structure, and we see no route to one at present. Two candidates are the convergence statements of Conjectures~\ref{conj:ccm} and~\ref{conj:restricted}, whose present status is given in Section~\ref{sec:conjectures}.
\item \textbf{A proof in which physical mechanisms replace arithmetic ones} is the realistic aim. Landau positivity and the many-copy structure are already physical, nondegeneracy could be variational, and integrality could come from degeneracies, indices or integral partition functions, whereas divisibility at the primes and cost control have no physical counterpart that we know of.
\end{enumerate}

In this third sense our answer is negative at present. We cannot design a second proof within theoretical or quantum physics, and for a design of this kind the obstruction is localized in two mechanisms, divisibility and cost control.

Four questions remain open on this part of the aim \tagJ.

\begin{question}[physical divisibility]\label{q:divisibility}
Is there a family of integral partition functions or indices of physical systems, with sizes computable without the primes, whose divisibility by each prime $p$ grows at the rate $\vartheta_p$ per derivative or $d_p$ per power, as the theta functions of the Alp\"oge--Claude proof and the Dwork series of the OpenAI proof do?
\end{question}

\begin{question}[coupled-copy amplification]\label{q:alkan}
Is there a system of $m$ coupled copies of a primon gas, or of a physical system coupled to it, in which the remainder of a prime sum enters linearly in $m$ while the cost of the coupling grows at most like $m^2/x$, as in Section~\ref{sec:integrality}? This is our reading of Alkan's request for a tensor power trick for primon systems \cite{alkan}.
\end{question}

\begin{question}[Dwork weight]\label{q:dwork}
Is there a structural reason for the identity $d_p = P(k_p = 1)|_{\beta = 1}$ of Appendix~\ref{sec:dwork}, for instance a primon description of the tags of \cite[Sec.~9]{openaiERH}?
\end{question}

\begin{question}[test cases]\label{q:tests}
Is there a proof of the Selberg analogue of RH by auxiliary objects for surfaces whose Fuchsian group has integral traces, and a proof of RH for curves over finite fields by a stability mechanism of Lee--Yang type that covers the cases of Section~\ref{sec:leeyang} with negative coefficients?
\end{question}

\section{The Techniques in Physics beyond the Riemann Hypothesis}\label{sec:transfer}

We now turn to the second part of the aim. It is the use of the techniques in physics, for results that need not be related to RH. The starting point is that the architecture of the proofs is not foreign to physics: several of its techniques are used there one at a time, most of them in proofs. We recall these instances, state the problems that the combination of the techniques suggests, and give one result that the new theorems make available.

\subsection{Where physics already argues with auxiliary objects}\label{sec:instances}

The conformal bootstrap proves bounds with a one-sided target and an auxiliary object. An assumption on the spectrum of a unitary conformal field theory is excluded by a linear functional that is nonnegative on every contribution that unitarity allows, which turns the crossing relation into a contradiction \cite{rrtv,prv19}. In two dimensions the same logic, applied to modular invariance, gives Hellerman's bound on the dimension of the lightest primary operator, $\Delta_1 < (c_L + c_R)/12 + 0.473695$, for unitary theories with no extended chiral algebra and central charges larger than one \cite{hellerman}.

In one case the relation with the mathematics of auxiliary functions is exact: the modular bootstrap bound for the chiral algebra $U(1)^c$ is the linear programming bound of Cohn and Elkies \cite{cohnelkies} for the density of sphere packings in dimension $2c$, and for $c = 4$ and $c = 12$ the analytic functionals of the bootstrap reproduce the functions with which the sphere packing problem was solved in dimensions $8$ and $24$ \cite{hmr}.

Integrality enters physical arguments in two ways. In the modular bootstrap the coefficients of the characters in a partition function are integers, and imposing this condition strengthens the numerical bounds: with a mild extra assumption, the bound on the gap for theories with $U(1)^c$ symmetry at $c = 3$ is reduced to the value that a known theory saturates \cite{fitzpatrickli}.

In topological phases integrality is the result. For interacting electrons on a torus, with a gap and a unique ground state, the Hall conductance is an integer multiple of $e^2/h$ up to corrections that are almost exponentially small in the linear size \cite{hastingsmichalakis}. By an argument of Oshikawa, a gap above a unique ground state is possible on a periodic lattice only when the number of particles per unit cell is an integer \cite{oshikawa}.

Amplification against a cost is found in the theory of entanglement. The area law for gapped spin chains, first proved by Hastings \cite{hastings07}, has a second proof by an auxiliary operator $K$, an approximate projection on the ground space \cite{aklv}. The operator fixes the ground states, shrinks the vectors orthogonal to them by a factor measured by $\Delta$, and has entanglement rank at most $D$ across a cut, and the area law follows if $D \cdot \Delta \leq \tfrac12$ \cite[Def.~2.1 and Cor.~2.4]{aklv}.

The operator is built from a Chebyshev polynomial of degree $\ell$ in a truncated Hamiltonian of norm at most $u$, so that the exponent of its gain grows like $\ell/\sqrt{u}$, while its entanglement rank is at most $(\ell d)^{O(\max\{\ell/s,\sqrt{\ell}\})}$ for spins of dimension $d$, where $s$ is the number of local terms around the cut that are not truncated \cite[Lems.~4.1 and~4.2]{aklv}. In two dimensions an area law for a cut of the lattice into two regions was proved in this way for frustration-free systems with a local gap \cite{aag}.

\begin{table}[h!]
\centering
\caption{Techniques of the 2026 proofs that are already used in physics, one or two at a time.}\label{tab:instances}
\small
\begin{tabular}{>{\raggedright\arraybackslash}p{3.3cm}>{\raggedright\arraybackslash}p{7.7cm}>{\raggedright\arraybackslash}p{3.4cm}}
\toprule
\textbf{Technique} & \textbf{Instance in physics} & \textbf{Source} \\
\midrule
One-sided target, auxiliary object & bounds of the conformal and modular bootstrap, proved by functionals of fixed sign & \cite{rrtv,prv19,hellerman,hmr} \\
Integrality & integer coefficients of characters in the modular bootstrap, quantized Hall conductance, gap with a unique ground state only at integer filling & \cite{fitzpatrickli,hastingsmichalakis,oshikawa} \\
Divisibility & by one integer fixed by a symmetry (Kramers pairs), with no family indexed by the primes & Section~\ref{sec:integrality} \\
Amplification with cost control & powers of an approximate ground-space projection against its entanglement rank & \cite{aklv,aag} \\
Many copies & asymptotic spectrum of tensors & \cite{strassen88,cvz} \\
Nondegeneracy & a product state with nonzero overlap with the ground state & \cite[Lem.~2.2]{aklv} \\
\bottomrule
\end{tabular}
\end{table}

Table~\ref{tab:instances} collects these instances, together with the many-copy limits of the asymptotic spectrum of tensors, to which the functionals of the OpenAI proof belong \cite{strassen88,cvz} \tagC. Each of them uses one or two of the techniques. None uses divisibility by a family of primes, and the cost that is controlled there is an entanglement rank, not an arithmetic quantity. To our knowledge the combination of an integral auxiliary object, a divisibility and an amplification with a controlled cost has not been used in physics, and it is what the proofs add.

\subsection{Transfer problems}\label{sec:problems}

We state four problems in which the techniques would be used in physics outside RH. They carry the label \tagJ, and each of them has a first step that can be checked against known results.

The first is the transcription of the proofs into physical statements: Theorems A to C of the shortened proof as statements on lattices of states in oscillator Fock spaces with dual-pair symmetry, and the upper bound of the OpenAI proof as a statement on asymptotic conversion rates of placed tensors. The aim is to separate the steps that use only Fock-space structure, convexity and many-copy limits from those that use formal groups, CM theory, Galois cohomology or digit arithmetic, and to complete Table~\ref{tab:transcription} row by row. The first group is the part of the proofs that physics can use as it stands, and a piece of it is available as the exact thermodynamic dictionary of Appendix~\ref{app:dictionary}.

The second problem concerns the functionals of the OpenAI proof. A geometric tensor functional assigns to a tensor whose legs are placed at the points of a configuration in Euclidean space a value that depends on the placement, and for a placement of positive diameter it defines a point of the asymptotic spectrum \cite[Sec.~4.2]{openaiERH} \tagC. The states of lattice models and of tensor networks are tensors of this kind. The problem is to evaluate the functionals on such states and to compare the values with conversion rates that are known independently: where a rate is known the comparison tests the statements labelled \tagC, and where none is known the functional gives a bound to be tested.

The third problem is in the bootstrap. Its functionals are real, and in the work that we know integrality enters as a constraint on the numerical search \cite{fitzpatrickli}, whereas in the 2026 proofs it does more: by Chebyshev's principle the divisibility of one integral object bounds a sum, and no optimization is involved. The problem is to obtain bounds of the modular bootstrap from the integrality and the divisibility of an auxiliary partition function. A first test is to recover in this way the two cases in which the functional is known in closed form, $c = 4$ and $c = 12$ \cite{hmr}.

The fourth problem is in many-body theory. In the proof of the area law the cost of amplification is an entanglement rank and the gain is obtained from powers of one operator, whereas the 2026 proofs keep a cost quadratic in the number of copies below a budget that is fixed in advance, and they do so by coupling the copies (Section~\ref{sec:integrality}). The problem is whether a coupled amplification of this kind exists for approximate ground-space projections, in which the gain is counted several times while the entanglement rank is not multiplied.

None of these problems is related to RH, and we have no result on any of them. What the proofs provide is a worked example of the combination of the techniques, checked by machine (Section~\ref{sec:architecture}).

\subsection{A result that uses the new theorems: central zeros in the primon gas}\label{sec:central}

The theorems themselves, as distinct from the techniques, also give results in the statistical mechanics of arithmetic gases. We give one for the primon gas of a number field, where ERH turns a conditional formula of Alkan into a statement on the critical inverse temperature. For a number field $K$ with discriminant $d_K$, signature $(r_1, r_2)$ and Euler--Kronecker constant $\gamma_K$, Alkan's invariant is
\begin{equation}\label{eq:SK}
S_K = 2 + 2\gamma_K + \log |d_K| - r_1(\gamma_E + \log 4\pi) - 2r_2(\gamma_E + \log 2\pi) = \sum_\gamma \frac{1}{\tfrac14 + \gamma^2},
\end{equation}
where the sum runs over the ordinates of the zeros of $\zeta_K$, counted with multiplicity \cite[Thm.~1.5]{alkan}.

We denote by $f_K(x) = e^{\gamma_E} \kappa_K \log \vartheta_K(x) \prod_{N\mathfrak{p} \leq x} (1 - 1/N\mathfrak{p})$ the function of Nicolas's inequality for $K$, where $\kappa_K$ is the residue of $\zeta_K$ at $s = 1$, the product runs over the prime ideals of norm at most $x$, and $\vartheta_K(x) = \sum_{N\mathfrak{p} \leq x} \log N\mathfrak{p}$. If $f_K(x) < 1$ for all large $x$, then $\beta_c(K) = \infty$. Under the Riemann hypothesis for $\zeta_K$ the following formula was proved by Alkan \cite[Thm.~1.5]{alkan}:
\begin{equation}\label{eq:alkan}
\sqrt{x}\, \log x\, \log f_K(x) = -2 - \sum_\gamma \frac{x^{i\gamma}}{\tfrac14 + \gamma^2} + O\Big( \frac{1}{\log x} \Big),
\end{equation}
from which it was deduced that $\beta_c(K) = \infty$ if $S_K < 2$, and that $\beta_c(K) = \tfrac32$ if $S_K > 2$ and the distinct nonnegative ordinates are linearly independent over $\mathbb{Q}$.

The second hypothesis excludes a zero at the central point, because a set that contains $0$ is linearly dependent, and Alkan notes that by the examples of Armitage \cite{armitage72} it cannot hold for all number fields. A central zero changes the threshold.

\begin{proposition}[Central zeros]\label{prop:central}
Let $m_0 \geq 0$ be the order of vanishing of $\zeta_K$ at $s = \tfrac12$. Then the following holds \tagU, using ERH.
\begin{enumerate}
\item $\limsup_{x \to \infty} \sqrt{x}\, \log x\, \log f_K(x) \leq S_K - 2 - 8m_0$, with equality if the distinct positive ordinates are linearly independent over $\mathbb{Q}$.
\item If $S_K < 2 + 8m_0$, then $f_K(x) < 1$ for all large $x$, and $\beta_c(K) = \infty$.
\item If $S_K > 2 + 8m_0$ and the distinct positive ordinates are linearly independent over $\mathbb{Q}$, then $\beta_c(K) = \tfrac32$.
\end{enumerate}
\end{proposition}

\begin{proof}
Formula~\eqref{eq:alkan} assumes only the Riemann hypothesis for $\zeta_K$: its proof \cite[Thm.~8.1]{alkan} does not use $\zeta_K(\tfrac12) \neq 0$, a hypothesis that enters only in \cite[Thm.~8.3]{alkan}. The zeros at $\gamma = 0$ contribute the constant $4m_0$ to the sum in Eq.~\eqref{eq:alkan} and to $S_K$. The other zeros contribute $\sum_{\gamma > 0} 2m_\gamma \cos(\gamma \log x)/(\tfrac14 + \gamma^2)$, which is at least $-(S_K - 4m_0)$, and when the positive ordinates are linearly independent this bound is approached for arbitrarily large $x$, by Kronecker's theorem applied to the ordinates below a height beyond which the tail of the series is small. This gives part~1. Part~2 follows from part~1 and from \cite[Prop.~4.5]{alkan}.

In part~3 the bound $\beta_c(K) \geq \tfrac32$ is \cite[Thm.~5.2]{alkan}, whose hypothesis concerns the non-real zeros only, so that it holds with a zero at $s = \tfrac12$.

For the opposite bound, part~1 gives $\log f_K(x) \geq c/(\sqrt{x}\, \log x)$ with $c = (S_K - 2 - 8m_0)/2 > 0$ for arbitrarily large $x$, whereas the tail $\tau_\beta^K(x) = \log \zeta_K(\beta) - \log Z_x^K(\beta)$ of the modes discarded at the level $x$, with $Z_x^K$ the partition function of the gas truncated at $x$, is $o(x^{-1/2}/\log x)$ for every $\beta > \tfrac32$ \cite[Lemma~4.6]{alkan}. Hence the inequality $\log f_K(x) < \tau_\beta^K(x)$, through which $\beta_c(K)$ is defined, fails for arbitrarily large $x$, and $\beta_c(K) \leq \tfrac32$ \cite[Prop.~4.5]{alkan}.
\end{proof}

The same shift applies to the last statement of \cite[Thm.~8.3]{alkan}. Under the Riemann hypothesis for $\zeta_K$ the inequality $\log f_K(x) < \tau_{3/2}^K(x)$ holds for all large $x$ if $S_K < 4 + 8m_0$, and it fails for arbitrarily large $x$ if $S_K > 4 + 8m_0$ and the distinct positive ordinates are linearly independent over $\mathbb{Q}$ \tagU, using ERH.

The mechanism is known in another context. In Chebyshev's bias for the distribution of Frobenius elements the real zeros of Artin $L$-functions can have a ``radical influence'', which is the subject of the article of Bailleul from which the field of the following example is taken \cite{bailleul}, and Proposition~\ref{prop:central} is the counterpart of this phenomenon for Alkan's invariant.

The shift is not vacuous. Let us consider $K = \mathbb{Q}\big( \sqrt{(5 + \sqrt{5})(41 + \sqrt{205})} \big)$, the field of Serre's example \cite{armitage72,bailleul}. It is totally real of degree eight, its Galois group is the quaternion group, its discriminant is $5^6 \cdot 41^6$, and $\zeta_K = \zeta\, L(\chi_5)\, L(\chi_{41})\, L(\chi_{205})\, L(\rho)^2$, where the $\chi_d$ are the characters of the three quadratic subfields and $\rho$ is the irreducible representation of dimension two. The character of $\rho$ is real, so that the root number of $L(s, \rho)$ is $\pm 1$, and we have used PARI/GP \cite{parigp} to find that it is $-1$ (check c12). Hence $L(\tfrac12, \rho) = 0$, and $m_0 \geq 2$ because this factor enters squared. The same computation indicates that the zero is of order one and that the other four factors do not vanish at $s = \tfrac12$, i.e.\ that $m_0 = 2$, but these computations are numerical and they carry no certified error bounds.

From Eq.~\eqref{eq:SK} we obtain $S_K = 16.154$, with $\gamma_K = 3.5412$, and the same value follows from the five factors, so that $2 < S_K < 18 \leq 2 + 8m_0$, for which the bound $m_0 \geq 2$ suffices. By Proposition~\ref{prop:central} we have $f_K(x) < 1$ for all large $x$ and $\beta_c(K) = \infty$, although $S_K > 2$. This conclusion uses ERH and the computed values of the root number and of $S_K$, which are numerical. Numerically we find that $\sqrt{x}\, \log x\, \log f_K(x)$ lies between $-12.4$ and $-5.9$ at all the levels $10^3 \leq x \leq 10^7$, which involve $663\,466$ prime ideals. Moreover every field with a central zero has $S_K \geq 4m_0 > 2$, so the criterion $S_K < 2$ never applies to such a field.

The proposition leaves one case open, stated here as a conjecture.

\begin{conjecture}[after Alkan]\label{conj:alkan}
For every number field $K$ with $S_K > 2 + 8m_0$, where $m_0$ is the order of vanishing of $\zeta_K$ at $s = \tfrac12$, the critical inverse temperature of the truncated primon gas of $K$ is $\beta_c(K) = \tfrac32$ \tagJ.
\end{conjecture}

By Proposition~\ref{prop:central} the conjecture holds when the distinct positive ordinates are linearly independent, and it asks to remove this hypothesis. For imaginary quadratic fields $S_K$ tends to infinity with $|d_K|$ under the Riemann hypothesis for these fields \cite{alkan}, and the central value of a quadratic Dirichlet $L$-function is expected not to vanish, so the conjecture should concern infinitely many fields. With it the threshold would take only the values $\tfrac32$ and $\infty$, apart from fields with $S_K = 2 + 8m_0$ (if there are any).

\section{Conclusions}\label{sec:conclusions}

The aim of this work was the use of the techniques of the 2026 proofs in physics, for a second proof of RH and for results that need not be related to it. The proofs are proofs by auxiliary objects in the tradition of Stepanov and Bombieri. They combine a one-sided target, Chebyshev's principle in product-formula form, divisibility at the primes, amplification by a tower of theta lifts or by Frobenius at an auxiliary prime, cost control by Galois cohomology or by explicit budgets, and nondegeneracy, with a balance of a linear gain against a quadratic cost.

The physical approaches produced a picture of the zeros as a spectrum, their local statistics, thermodynamic and scattering reformulations, several equivalent forms of RH and an argument for square-root bounds on sums over primes, but no proof. The comparison with the proofs suggests why. In our reading the spectral program did not succeed because it emulated the cohomological paradigm, whose positivity half has no known counterpart over $\mathbb{Q}$. The line that aimed at bounds for sums over primes had the target of the proofs, and like the other physical approaches reviewed here it lacked integrality and divisibility.

Once RH is known a Hilbert--P\'olya operator exists after the fact, so the content of the program was an a priori positivity, and that positivity is narrow: on a range of scales of length two Weil's form takes values below $6 \times 10^{-30}$ on normalized test functions, and on a range of length $L$ the margin is at most of the order of $\exp(-4\pi\, e^{L})$, up to powers of $e^L$, by the theorem of Connes and Kastoris. Without RH the positivity is known on short ranges only, where no prime enters. Physics was close in several ingredients. It used them as identities and for spectra instead of as one-sided inequalities and for sizes.

For a second proof we have considered the routes in the style of the earlier attempts and a design along new lines. A spectral proof would follow from either of two convergence conjectures that go back to Connes, Consani and Moscovici, if one of them were proved without RH. Under RH a convergence of this kind was proved by Suzuki for a neighbouring family of operators, and the convergence of the minimizers was reduced by Andrews, Connes and La Gatta to lower bounds for the small eigenvalues of the restricted form. The statistical route needs a counting argument in place of a central limit theorem, and the stability route needs a class of stable polynomials wider than the ferromagnetic one.

The new design, a stability bound for a class of integral systems against a trial configuration, needs physical sources of divisibility at the primes and of cost control. We know none, and our answer is negative at present: we cannot design a second proof within theoretical or quantum physics, and for this design the obstruction is localized in these two mechanisms. Four questions on this part of the aim are left open.

For the use of the techniques in physics the situation is more open. Auxiliary functionals of fixed sign, integrality and amplification against a cost are already used there one at a time, in the bootstrap, in topological phases and in the area law, while their combination is what the proofs add. We have stated four transfer problems: the transcription of the proofs, tensor functionals on lattice states, integral auxiliary objects in the modular bootstrap and coupled amplification in many-body theory. One result is available now: in the primon gas of a number field a zero of order $m_0$ at the central point moves the threshold of Alkan's invariant from $2$ to $2 + 8m_0$ (Proposition~\ref{prop:central}), and for a field of degree eight the critical inverse temperature is infinite although the invariant exceeds $2$, given the computed values of the root number and of the invariant.

These conclusions take the three formal developments as proofs. A human audit of one of them is in progress, and the statements that depend on them are marked in the text. The transfer problems are stated without results. The status of the main statements is collected in Table~\ref{tab:status}.

\begin{table}[h!]
\centering
\caption{Status of the main statements of Sections~\ref{sec:proofs} to~\ref{sec:transfer}. The statements of the appendices are listed in Table~\ref{tab:audit}.}\label{tab:status}
\small
\begin{tabular}{>{\raggedright\arraybackslash}p{9.0cm}>{\raggedright\arraybackslash}p{2.4cm}>{\raggedright\arraybackslash}p{3.0cm}}
\toprule
\textbf{Statement} & \textbf{Status} & \textbf{Where} \\
\midrule
RH, GRH for Dirichlet $L$-functions and ERH for all number fields & proved, formal & \cite{alpogenote,sernau,openaiERH} \\
Hilbert--P\'olya operator $H_W$ after the fact & \tagU, using RH & Remark~\ref{rem:aposteriori} \\
Weil's form in the scale variable (its zero side is a sum of squares using RH) & \tagU & Eq.~\eqref{eq:weilu} \\
Restricted form: $\lambda_1 < 6 \times 10^{-30}$ at $L = 2$, low zeros from four primes & numerical, after \cite{cc21,ccm25,acl} & Table~\ref{tab:margin}, checks c10, c11 and c13 \\
Restricted form: $0 < \lambda_1(L) \leq C' L^{3} e^{9L/2} \exp(-4\pi e^{L})$ for large $L$ & \tagU, using RH, after \cite{ck26} & Eq.~\eqref{eq:ckbound} \\
Restricted form: positivity on short intervals & \tagU, after \cite{cc20,suzuki26a} & Sec.~\ref{sec:margin} \\
$\Lambda = 0$, Nicolas's inequality for all $x$, $\beta_c(\mathbb{Q}) = \infty$, Montgomery's theorem in its range & \tagU, using RH & Sec.~\ref{sec:settle} \\
Convergence of the operators of Connes, Consani and Moscovici & \tagJ & Conj.~\ref{conj:ccm} \\
Convergence of the eigenvalues of Suzuki's operators to the ordinates & \tagU, using RH, \cite{suzuki26b} & Sec.~\ref{sec:conjectures} \\
Convergence of the zeros of Weil minimizers at the rate $\exp(-c\, e^{L})$ & \tagJ & Conj.~\ref{conj:restricted} \\
No such rate holds uniformly in the ordinate & \tagU, using RH & Sec.~\ref{sec:conjectures} \\
Hasse's theorem as a Lee--Yang statement for two spins, failure of the literal analogue in genus two & \tagU & Sec.~\ref{sec:leeyang} \\
Independent copies do not amplify & \tagU & Sec.~\ref{sec:thermoroute} \\
Variational reading of the OpenAI proof & reading, \tagC & Sec.~\ref{sec:variational} \\
Chebyshev's bound as an entropy bound & \tagU & Sec.~\ref{sec:integrality} \\
A mechanism that uses only a functional equation and the positivity of the smooth part of a trace formula cannot prove RH & \tagU & Sec.~\ref{sec:tests} \\
Physical divisibility, coupled copies, Dwork weight, test cases & open, \tagJ & Questions~\ref{q:divisibility} to~\ref{q:tests} \\
Techniques used in physics one or two at a time & literature & Table~\ref{tab:instances} \\
Four transfer problems & open, \tagJ & Sec.~\ref{sec:problems} \\
$\beta_c(K) \geq \frac32$, and $\beta_c(K) = \infty$ if $S_K < 2 + 8m_0$ & \tagU, using ERH & Prop.~\ref{prop:central} \\
A field of degree eight with $m_0 \geq 2$, $S_K = 16.15$ and $\beta_c(K) = \infty$ & numerical, with Prop.~\ref{prop:central} & Sec.~\ref{sec:central}, check c12 \\
$\beta_c(K) = \frac32$ if $S_K > 2 + 8m_0$, without linear independence & \tagJ & Conj.~\ref{conj:alkan} \\
\bottomrule
\end{tabular}
\end{table}

\section*{Acknowledgments}

The author acknowledges funding from Researach projects 2025-2732-18, Ministerio de Ciencia y 
Universidades, Gobierno de España and P-8912-2025 Fundacion Seneca (CARM, Murcia, España).

\noindent\emph{AI disclosure statement.} The main ideas are from the author.  AI systems were used in the preparation of this article. A first version of the text was drafted by the author, and the present text was restructured, edited and checked against the cited sources with Claude (Anthropic) and the author, in its last revision with the model Claude Fable 5.2. Claude also wrote and ran the scripts of the numerical checks, and searched and read the literature of 2026. The author provide a final check out. Responsibility for the content of the article rests with the author.

\noindent\emph{Data availability statement.} No experimental data were generated. The numbers of Sections~\ref{sec:margin}, \ref{sec:settle}, \ref{sec:conjectures} and~\ref{sec:central} and of the appendices are reproduced by scripts in Python and PARI/GP: the explicit formula in the forms~\eqref{eq:weil} and~\eqref{eq:weilu}, Weil's form on bounded ranges of scales, Alkan's invariant, Nicolas's inequality and the field with a central zero, the wire rates and the Bose measure, the primon marginals, the weights of Eq.~\eqref{eq:vent}, and the gauge identity, the ring ladders and the modulated states of Appendix~\ref{app:nogo}. The scripts, four of which are cited in the text as checks c10 to c13, and their logs are available from the author upon reasonable request.

\clearpage
\appendix

\section{The Thermodynamic Dictionary of Arithmetic Tensor Geometry}\label{app:dictionary}

In this appendix the statistical-mechanics language of the OpenAI proof is made exact where it is exact, as it is used in Sections~\ref{sec:oa} and~\ref{sec:variational}, and it is compared with the primon gas of Section~\ref{sec:statmech}. We call the OpenAI manuscript \cite{openaiERH} the ERH manuscript, and the Euclidean prices are recalled first.

\subsection{Euclidean prices and mean width}\label{sec:prices}

We denote by $\mathcal{T}_k$ the semiring of $k$-way tensors over a field $\mathbb{K}$ (with direct sum $\oplus$ and tensor product $\otimes$) and by $\Delta(\mathcal{T}_k)$ Strassen's asymptotic spectrum, the space of monotone semiring homomorphisms $F : \mathcal{T}_k \to \mathbb{R}_{\geq 0}$ with $F(X \oplus Y) = F(X) + F(Y)$, $F(X \otimes Y) = F(X)F(Y)$ and $F(\langle r \rangle) = r$ for the diagonal unit tensors $\langle r \rangle$ \cite{strassen88}.

\begin{definition}[Spatial placement and mean width]\label{def:meanwidth}
A \emph{spatial configuration} of order $k$ in $\mathbb{R}^d$ is an ordered tuple $S = (x_1, \dots, x_k) \in (\mathbb{R}^d)^k$ assigning a Euclidean coordinate $x_i$ to the $i$-th tensor factor. The \emph{mean width} $W(S)$ of $S$ is the average width of its convex hull over the unit sphere $\mathbb{S}^{d-1}$ with normalized Haar measure $\sigma$, divided by the constant $\omega_d$ that gives a segment its length \cite{openai379}:
\begin{equation}\label{eq:meanwidth}
W(S) := \frac{1}{\omega_d} \int_{\mathbb{S}^{d-1}} \left( \max_{1 \leq i \leq k} \langle u, x_i \rangle - \min_{1 \leq i \leq k} \langle u, x_i \rangle \right) d\sigma(u).
\end{equation}
Here $\omega_d := \int_{\mathbb{S}^{d-1}} |u_1| \, d\sigma(u) = \Gamma(d/2) / \big( \sqrt{\pi}\, \Gamma((d+1)/2) \big)$, so that $\omega_2 = 2/\pi$ and $\omega_3 = 1/2$. Equivalently, $W(S) = \sqrt{2\pi}\, \mathbb{E} \max_{1 \leq i \leq k} \langle g, x_i \rangle$ for a standard Gaussian vector $g$ in $\mathbb{R}^d$ \cite{openai379}.
\end{definition}

\begin{theorem}[Euclidean prices, OpenAI {\cite[Theorem~1.1]{openai379}}]\label{thm:price}
Let $\mathbb{K}$ be any field. There is a compatible assignment of a \emph{logarithmic geometric price} $f_S(T)$ to every tensor $T$ over $\mathbb{K}$ whose indices are placed at the points of a configuration $S \subset \mathbb{R}^d$, with the following properties \tagC.
\begin{enumerate}
\item A bit shared by two points $x_i$ and $x_j$ costs $\|x_i - x_j\|_2$. More generally, a $q$-valued label shared by all the points of $S$ costs $W(S) \log_2 q$.
\item If $S$ has positive diameter, there is a spectral point $F_S$ such that $f_S(T) = W(S) \log_2 F_S(T)$ for every tensor $T$ placed in $S$. Compatibility means that enlarging $S$ leaves the price unchanged.
\item For $T \neq 0$ the price depends on the placement only through the distances $\|x_i - x_j\|_2$, and it is multiplied by $t$ when the placement is dilated by a factor $t \geq 0$.
\end{enumerate}
\end{theorem}

A bit shared by the three vertices of a unit equilateral triangle thus costs the mean width $3/2$ of the triangle, against $3$ for three bits shared along the edges. The quantity $W(S)$ is called by Eto the temperature of a label shared at the points of $S$ \cite[Sec.~4.4]{eto}, while in the ERH manuscript placements in the plane and natural logarithms are used, and $W(S)$ is written as $\int h_S \, d\mu$, where $h_S$ is the support function of $S$ and $\mu$ is half the arc length on the unit circle. For finite $S$ this is the mean-width diversity of Bryant and Tupper, for which the manuscript refers to \cite[Example~10]{bryanttupper14} \cite[Sec.~4.2]{openaiERH} (see also \cite{bryanttupper}). We follow these conventions from now on.

A geometric tensor functional $H$ in the sense of \cite[Sec.~4.2]{openaiERH} takes the value $W(S) \log r$ on a label with $r$ values shared at the points of $S$, and for $S$ of positive diameter the map $T \mapsto \exp\big( H(T)/W(S) \big)$ is a point of the asymptotic spectrum \cite[Sec.~4.2]{openaiERH}, \cite[Sec.~4.5]{eto}~\tagC.

\subsection{An exact thermodynamic dictionary}\label{sec:thermo}

The rules collected in this subsection are taken from the ERH manuscript, and each of them is a property of the tensor functionals and carries the label \tagC. The thermodynamic reading attached to each rule is an elementary identity, labelled \tagU, and the numerical statements are reproduced by the scripts listed in the data availability statement.

\subsubsection{Direct sums and the Gibbs variational principle}\label{sec:directsums}

We consider tensors $T_1, \dots, T_M$ placed at the points of a finite set $S$ in the plane, with values $c_j = H(T_j)$ under a geometric tensor functional $H$. The value of the direct sum of the $T_j$, placed in $S$, is given by the rule \cite[Sec.~4.2]{openaiERH}~\tagC:
\begin{equation}\label{eq:soft}
H\Big( \bigoplus_{j=1}^{M} T_j \Big) = \soft_w(c_1, \dots, c_M) := w \log \sum_{j=1}^{M} e^{c_j / w}, \qquad w = W(S) > 0,
\end{equation}
with $\soft_0 = \max$. For an ordinary sum of tensors in the same spaces the following bound is proved in \cite[Eq.~(4.2)]{openaiERH}~\tagC:
\begin{equation}\label{eq:sumbound}
H\Big( \sum_{j=1}^{M} T_j \Big) \leq \soft_{W(S)}(c_1, \dots, c_M) \leq \max_j c_j + W(S) \log M.
\end{equation}

To read Eq.~\eqref{eq:soft} as a free energy we put $E_j := -c_j$ and take $w$ as a temperature, so that $\soft_w(c) = -F$, where $F = -w \log \sum_j e^{-E_j/w}$ is the free energy of a system with $M$ states of energies $E_j$ at temperature $w$. From the Gibbs variational principle we then obtain, for every $w > 0$ \tagU:
\begin{equation}\label{eq:gibbs}
\soft_w(c) = \max_{\rho \in \Delta_M} \Big( \sum_{j=1}^{M} \rho_j c_j + w\, \mathcal{S}(\rho) \Big), \qquad \mathcal{S}(\rho) = -\sum_{j=1}^{M} \rho_j \log \rho_j,
\end{equation}
where $\Delta_M$ is the probability simplex. The maximum is attained only at the Gibbs weights:
\begin{equation}\label{eq:gibbsweights}
\rho^*_j = \frac{e^{c_j/w}}{\sum_{k} e^{c_k/w}}.
\end{equation}

The maximum of the values is recovered in the limit $w \to 0$, and $M$ equal values give $c + w \log M$, the entropy of mixing of $M$ equally weighted states at temperature $w$. In this exact sense the mean width is a temperature. On the simplex the equilibrium weights are those of Eq.~\eqref{eq:gibbsweights}, and Bose--Einstein occupations appear only when the states are occupation numbers of a mode, as in Section~\ref{sec:wire}.

\subsubsection{Pressure of an array}\label{sec:pressure}

A pressure is also assigned in the ERH manuscript to infinite families of tensors \cite[Sec.~7.1]{openaiERH}. An array has finitely many placed legs, some of which are designated as degree legs, with indices $0, 1, 2, \dots$ and a score $b$ per unit of degree. For $N$ copies of the array and prescribed degree totals $D$, a finite tensor $T_{N,D}$ (called a sector) is obtained by projection, and its rate and the pressure of the array are defined as \cite[Def.~7.1]{openaiERH}~\tagC:
\begin{equation}\label{eq:pressure}
r(N, D) = \frac{H(T_{N,D}) + b \cdot D}{N}, \qquad R = \sup \limsup_{N \to \infty} r(N, D),
\end{equation}
where the supremum runs over sequences with $D = O(N)$. The manuscript also allows a marker variable with a charge per power, which is not needed here.

Each rate is affine in the scores, so $R$ is convex in them, and its joint convexity in placements and scores is proved in the manuscript \tagC. The slope of $R$ in a score is the degree per copy of nearly optimal sectors \cite[Sec.~5.4]{eto}.

Passing to subsequences along which $D/N$ converges, we can rewrite the definition as:
\begin{equation}\label{eq:legendre}
R(b) = \sup_{\delta} \big( \sigma(\delta) + b \cdot \delta \big),
\end{equation}
where $\sigma(\delta)$ is the largest upper growth rate $\limsup H(T_{N,D})/N$ along sequences with $D/N \to \delta$. Thus the pressure is a Legendre--Fenchel transform, in which the score plays the role of a chemical potential, the degree per copy that of a density, and the entropy-like quantity $\sigma$ is the growth rate of the value of the sectors, not a Shannon entropy of weights.

\subsubsection{The wire: one bosonic mode}\label{sec:wire}

We consider the Bose system \cite[Sec.~7.2]{openaiERH} with one row and one tap. With row and tap totals both equal to $d$ in $N$ copies its sector is a wire (a diagonal tensor of dimension $\binom{N+d-1}{d}$, the number of weak compositions of $d$ into $N$ parts). When the tap pair minus the row pair is $A = (x, -a)$ with $a > 0$, the value of the sector is $|x| \log \binom{N+d-1}{d}$ and its score is $-ad$, so that \cite[Sec.~7.4]{openaiERH}~\tagC:
\begin{equation}\label{eq:wire}
\frac{R}{|x|} = \sup_{N, d} \frac{1}{N} \log \left[ \binom{N+d-1}{d} e^{-ad/|x|} \right] = \log \frac{1}{1 - e^{-a/|x|}}.
\end{equation}

The binomial coefficient counts the ways of distributing $d$ indistinguishable quanta among $N$ slots, which is Bose counting, and the reading can be made exact \tagU. We put $T := |x|$, $\varepsilon := a$ and $d = nN$, and with Stirling's formula we obtain:
\begin{equation}\label{eq:boseentropy}
\lim_{N \to \infty} \frac{1}{N} \log \binom{N + nN - 1}{nN} = s(n) := (1+n) \log(1+n) - n \log n,
\end{equation}
the entropy per mode of an ideal Bose gas with mean occupation $n$. The supremum in Eq.~\eqref{eq:wire} is then $\sup_{n \geq 0} \big( s(n) - n\varepsilon/T \big)$, and it is attained where $s'(n) = \log\big( (1+n)/n \big) = \varepsilon/T$, i.e.\ at the Bose--Einstein occupation of a mode of energy $\varepsilon$ at temperature $T$:
\begin{equation}\label{eq:be}
n^* = \frac{1}{e^{\varepsilon/T} - 1},
\end{equation}
and its value is $\log(1 + n^*) = -\log(1 - e^{-\varepsilon/T})$, so that $R = T \log Z_1 = -F_1$, where $Z_1 = \sum_{k \geq 0} e^{-k\varepsilon/T}$ is the partition function of one bosonic mode and $F_1$ its free energy.

For finite $N$ every rate stays below the limit. The reason is that the sum over $d$ of the bracket in Eq.~\eqref{eq:wire} equals $(1 - e^{-a/|x|})^{-N}$ \cite[Sec.~7.4]{openaiERH}. For $T = 1$ and $\varepsilon = \log 2$ we find (as Eto does) the best rates $0.455$ at $N = 10$ and $0.658$ at $N = 100$, against the limit $\log 2 \approx 0.693$, and the optimal degree per copy tends to $n^* = 1$. This computation and the Bose--Einstein maximizer are recorded by Eto as an analogy that is exact for this model \cite[Sec.~5.4]{eto}. In the dictionary the temperature is the length $|x|$ of the wire, which is its mean width, as in Section~\ref{sec:directsums}.

\subsubsection{The Bose measure is a fluctuation measure}\label{sec:bosemeasure}

The pressures of linear models are computed in the manuscript with a measure $\nu$ on the punctured momentum plane that integrates the gain $A(P)_+$, where $A(P) = x \cdot P - a$, to the wire pressure \cite[Eq.~(7.2)]{openaiERH}:
\begin{equation}\label{eq:bosemeasure}
\int A(P)_+ \, d\nu(P) = |x| \log \frac{1}{1 - e^{-a/|x|}}.
\end{equation}
For a unit vector $x$ the projection of $\nu$ onto the line $\mathbb{R}x$ has, off zero, the density $\rho(y) = 1/\big( 4\sinh^2(y/2) \big) = \sum_{n \geq 1} n e^{-n|y|}$, and the existence and uniqueness of the measure are proved there \cite[Sec.~7.4]{openaiERH}.

We show that this density is the fluctuation of a Bose occupation \tagU. With $\bar{n}(y) := 1/(e^{|y|} - 1)$ we obtain:
\begin{equation}\label{eq:variance}
\rho(y) = \bar{n}(y) \big( \bar{n}(y) + 1 \big) = -\frac{d\bar{n}}{d|y|} = \operatorname{Var}_y(k),
\end{equation}
the variance of the occupation $k$ of a mode of energy $|y|$ at unit temperature, whose law is geometric, $P(k) = (1 - e^{-|y|}) e^{-k|y|}$. For a unit vector $x$, Eq.~\eqref{eq:bosemeasure} then reads $F(a) = \int_a^\infty (y - a) \operatorname{Var}_y(k) \, dy$ with $F(a) = -\log(1 - e^{-a})$, so that the free energy of the mode is the double integral of its occupation variance, and the second derivative $F''(a) = \operatorname{Var}_a(k)$ is the fluctuation--response relation of the mode. This reading is not in the manuscript or in Eto's guide.

\subsubsection{The tensor product inequality}\label{sec:product}

The local functionals at the finite places are brought in through a tensor version of the product formula $\prod_v |x|_v = 1$ for $x \in K^\times$. For a nonzero integral tensor $T$ over a number field $K$ (with its indices placed in the plane) and a parameter $\lambda > 0$ it reads \cite[Theorem~4.2]{openaiERH}~\tagC:
\begin{equation}\label{eq:product}
0 \leq \sum_{v \nmid \infty} n_v \big( H(T) - B_v(T) \big) \leq \lambda \sum_{v \mid \infty} n_v \log \|T\|_v .
\end{equation}
Here $v$ runs over the places of $K$, $n_v = [K_v : \mathbb{Q}_{v_0}] / [K : \mathbb{Q}]$ for $v$ above the place $v_0$ of $\mathbb{Q}$, and $\|T\|_v$ is the norm of the coefficient array of $T$ at $v$, the maximum norm at a finite place and the Euclidean norm at an infinite one.

The functional $H$ is a geometric tensor functional in characteristic zero, fixed once for all number fields \cite[Sec.~4]{openaiERH}. The quantity $B_v(T)$ is defined as the supremum of $P_v(T)$ over the tensor functionals $P_v$ at $v$ with parameter $\lambda$ that satisfy $P_v(T') \leq H(T') + \lambda \log \|T'\|_v$ for every nonzero tensor $T'$, and each summand on the left is nonnegative. Over $\mathbb{Q}$ with $\lambda = 1$ we recover the classical product formula, since a nonzero integer $n$ in place of $T$ gives the summand $v_p(n) \log p$ at the prime $p$ and the bound $\log |n|$ \cite[Eq.~(2.6)]{openaiERH}.

\subsubsection{Where these rules enter the OpenAI argument}\label{sec:argument}

The prime sum~\eqref{eq:primesum} and the lower bound~\eqref{eq:lowerbound} are those of Section~\ref{sec:oa}. A zero off the line makes the sum exceed its main term $\log q$ by at least $m^{-1+\xi}$ for a whole range of dilations, with $m \asymp X^{1/2 - \delta}$ \cite[Eq.~(2.3) and Lemma~3.3]{openaiERH}, and two bounds on the excess per output $e(T)$ of a family of tensors are then compared \cite[Eq.~(2.7)]{openaiERH}. The direct-sum rule~\eqref{eq:soft} is used throughout.

The pressures of Sections~\ref{sec:pressure} to~\ref{sec:bosemeasure} are developed in Part~II of the manuscript and serve the arithmetic part, where each tag at a prime $p$ lowers the score by $d_p \log p$ per power (in the units of the product formula), and this is how the weight of Eq.~\eqref{eq:primesum} enters \cite[Sec.~2.6]{openaiERH}, \cite[Secs.~6.6 and~6.7]{eto}. The geometric construction rests instead on the width calculus of the functionals and on reflections \cite[Sec.~6]{eto}. The thermodynamic reading of this appendix is not needed to state or to check these steps, and the contradiction itself is a comparison of two asymptotic bounds, not a statement about an equilibrium state.

\subsection{The primon gas and the Hilbert--P\'olya program}\label{sec:primon}

In Table~\ref{tab:comparison} the spectral program is compared with the way the primes are used in the ERH argument.

\begin{table}[h!]
\centering
\caption{The Hilbert--P\'olya program and the ERH argument of arithmetic tensor geometry.}\label{tab:comparison}
\begin{tabular}{>{\raggedright\arraybackslash}p{2.9cm}>{\raggedright\arraybackslash}p{5.6cm}>{\raggedright\arraybackslash}p{6.0cm}}
\toprule
 & \textbf{Hilbert--P\'olya program} & \textbf{Arithmetic tensor geometry} \\
\midrule
Physical picture & One quantum system whose energy levels are the ordinates $\gamma$. & Convex functionals on placed tensors, with exact thermodynamic identities for direct sums and wires (Section~\ref{sec:thermo}). \\
Central object & A self-adjoint operator $H$ on a Hilbert space. & Tensors placed in the plane, with functionals at each place $v$ of a number field. \\
Role of primes & Periodic orbits of length $k \log p$ in trace formulas. & Weight $d_p \log p$ in the prime sum~\eqref{eq:primesum}, from Dwork's splitting function. \\
Mechanism & Self-adjointness gives real eigenvalues, hence $\mathrm{Re}\,\rho = \tfrac{1}{2}$. & The bound $e(T) \leq o(1)$ contradicts $e(T) \geq c_0 A - o(A)$, $A = \lfloor \sqrt{\log m} \rfloor$. \\
\bottomrule
\end{tabular}
\end{table}

\subsubsection{The free primon gas}\label{sec:freeprimons}

Let us denote by $\F = \bigotimes'_p \ell^2(\mathbb{N}_0)$ the bosonic Fock space with one mode for each prime, taken with respect to the vacuum vectors $|0_p\rangle$, whose basis vectors $|n\rangle = \bigotimes_p |k_p\rangle$ correspond to the positive integers $n = \prod_p p^{k_p}$, so that $\F \cong \ell^2(\mathbb{N})$. The free primon Hamiltonian
\begin{equation}\label{eq:Hprim}
\Hprim = \sum_{p} (\log p)\, a_p^\dagger a_p, \qquad \Hprim |n\rangle = (\log n)\, |n\rangle,
\end{equation}
has the partition function $\mathrm{Tr}\, e^{-\beta \Hprim} = \sum_{n \geq 1} n^{-\beta} = \zeta(\beta)$ for $\mathrm{Re}\,\beta > 1$ \cite{julia,spector}. For real $\beta > 1$ the integer $n$ is given the probability $n^{-\beta}/\zeta(\beta)$ by the Gibbs state, and from the Euler product we find that the occupations $k_p$ are independent, with geometric laws and Bose--Einstein means \tagU:
\begin{equation}\label{eq:primongibbs}
P(k_p = k) = (1 - p^{-\beta})\, p^{-k\beta}, \qquad \bar{n}_p = \frac{1}{p^{\beta} - 1}.
\end{equation}
These are the occupations~\eqref{eq:be} with energy $\log p$ and temperature $1/\beta$.

The mean energy $-\zeta'(\beta)/\zeta(\beta) = \sum_p \bar{n}_p \log p$ diverges as $\beta \to 1^+$, which is the Hagedorn transition of the gas, and for $\beta \leq 1$ there is no Gibbs state on $\F$ because $\mathrm{Tr}\, e^{-\beta \Hprim} = \infty$ \tagU. In Spector's supersymmetric version the grading $(-1)^F$ of the fermionic primons becomes the M\"obius function $\mu(n)$, so that the graded partition function of the fermionic gas is $\sum_n \mu(n) n^{-\beta} = 1/\zeta(\beta)$, and the supersymmetry of the combined gas is expressed by M\"obius inversion \cite{spector}.

The spectrum of $\Hprim$ is $\{\log n\}$ (with $e^{E}$ levels below $E$), while the number of zeros with $0 < \gamma \leq T$ is $N(T) = (T/2\pi) \log(T/2\pi) - T/2\pi + O(\log T)$ \cite{titchmarsh}. The free primon Hamiltonian is therefore not a Hilbert--P\'olya operator. Any candidate built on it has to change the counting of levels from exponential to $T \log T$ growth.

\subsubsection{The Dwork weight and the one-primon probability}\label{sec:dwork}

In the ERH manuscript the weight $d_p = (p-1)/p^2$ of Eq.~\eqref{eq:primesum} comes from Dwork's splitting function: the coefficient of degree $j$ of a correction series has $p$-adic valuation at least $j\, d_p$ \cite[Sec.~2.6]{openaiERH}, \cite[Sec.~6.6]{eto}. It is noted in the manuscript that replacing $1/p$ by $d_p$ has a negligible effect in the ranges it uses. In the primon gas at $\beta = 1$ the probability of exactly one primon in the mode $p$ is \tagU:
\begin{equation}\label{eq:dwork}
P(k_p = 1)\big|_{\beta = 1} = \Big( 1 - \frac{1}{p} \Big) \frac{1}{p} = \frac{p - 1}{p^2} = d_p .
\end{equation}
The marginal law of each mode exists at $\beta = 1$, although the Gibbs state does not: under the product of these marginals $\sum_p P(k_p \geq 1) = \sum_p 1/p = \infty$, so by the Borel--Cantelli lemma almost every configuration has infinitely many occupied modes and corresponds to no vector of $\F$ \tagU. We have no explanation of the coincidence~\eqref{eq:dwork}, and nothing in this paper depends on it.

\subsubsection{Can a Hilbert--P\'olya operator be extracted from tensor functionals?}\label{sec:extraction}

Three features of the ERH argument stand in the way of extracting a self-adjoint operator whose eigenvalues are the ordinates $\gamma$.
\begin{enumerate}
\item \textbf{Inequality instead of spectral identity.} The argument proceeds by contradiction between the two bounds of Section~\ref{sec:oa}, and in it no individual zero is parametrized and no resolvent is constructed.
\item \textbf{Convex nonlinearity.} Prices and pressures are convex, positively homogeneous functionals on families of tensors, not quadratic forms on a Hilbert space.
\item \textbf{No unitary dynamics.} The asymptotic parameters are the prime scale $X$, the multiplicity $m$ and the number of copies $N$. None is the time of a one-parameter unitary group $e^{-itH}$.
\end{enumerate}

\begin{remark}[Two routes and what they give]\label{rem:routes}
The thermodynamic formalism suggests two routes toward an operator, and both can be tested on the primon gas. In hyperbolic dynamics the topological pressure is the logarithm of the leading eigenvalue of a Ruelle transfer operator \cite{ruelle}, and the Selberg zeta function of the modular surface was expressed by Mayer through Fredholm determinants of the transfer operator of the Gauss map \cite{mayer91}. No analogue is known for $\zeta(s)$ itself, and the pressure~\eqref{eq:pressure} is a supremum over sectors of tensors, not the spectral radius of a known operator.

The second route is the Gelfand--Naimark--Segal (GNS) construction at an equilibrium state. For the Gibbs state of the primon gas at $\beta > 1$ the GNS space can be identified with the Hilbert--Schmidt operators on $\ell^2(\mathbb{N})$, and we find for the generator of the modular group $K = -\log \Delta = \beta (\Hprim \otimes 1 - 1 \otimes \Hprim)$ \tagU. The same holds for the extremal KMS$_\beta$ states of the Bost--Connes system, which are of type I$_\infty$ for $\beta > 1$ \cite{bostconnes}.

The eigenvalues of $K$ are the numbers $\beta \log(m/n)$, one for each positive rational $m/n$, each with infinite multiplicity, so this route reproduces the logarithms of the rationals, not the zeros. A Hamiltonian with the zeros as its spectrum needs another state or another algebra. Remark~\ref{rem:aposteriori} uses Weil's distribution on the convolution algebra of $\mathbb{R}_+^\times$, which is positive because RH holds.
\end{remark}

\section{No-Go Results for Tensor-Network Hamiltonians on the Primon Fock Space}\label{app:nogo}\label{sec:setting}

This appendix contains the no-go results. We show that Hamiltonians of the form $D + \Hprim + \lambda V$ (on the tensor product of a scale axis with the primon Fock space) cannot have the zeros of $\zeta$ as their spectrum for three classes of interactions $V$: local in the logarithmic scale, bounded on an interval of scales, and dilation invariant. Interactions arranged in layers of the scale with bounded terms, as in a tensor network of the type of the multiscale entanglement renormalization ansatz (MERA) \cite{vidal}, belong to the first two classes (Section~\ref{sec:classes}), and the results support the diagnosis of Section~\ref{sec:case}. The results concern these operators on the Fock--dilation space, and they do not exclude other Hamiltonians that can be attached to a tensor network.

\subsection{The Fock--dilation space}\label{sec:fockdilation}

\begin{definition}[Fock--dilation space]\label{def:hilbert}
Let $\Hil = L^2(\mathbb{R}^\times_+, dx/x) \otimes \F$, with $\F$ the primon Fock space of Section~\ref{sec:freeprimons}. With $u = \log x$ the first factor is $L^2(\mathbb{R}, du)$, and $\Hil$ is identified with $L^2(\mathbb{R}; \F)$. The dilation generator is $D = -ix\,\partial_x = -i\,\partial_u$, so that $e^{-itD}\psi(x) = \psi(e^{-t}x)$. Let $\mathcal{D}_0 \subset \Hil$ be the span of the functions $\varphi(u)\,|n\rangle$ with $\varphi \in C_c^\infty(\mathbb{R})$ and $n \in \mathbb{N}$, the finite-particle, compactly supported smooth functions.
\end{definition}

Note that the local factor $\ell^2(\mathbb{N}_0)$ at $p$ carries the occupation of one mode. It is not $L^2(\mathbb{Q}_p)$, and $\Hil$ is not a space of functions on the adeles: the places only index the factors. The free Hamiltonian is defined as:
\begin{equation}\label{eq:H0}
H_0 = D \otimes 1 + 1 \otimes \Hprim .
\end{equation}

\begin{lemma}\label{lem:H0}
$H_0$ is essentially self-adjoint on $\mathcal{D}_0$. With $(G\Psi)(u) = e^{-iu\Hprim}\Psi(u)$ one has $H_0 = G (D \otimes 1) G^{-1}$, so the spectrum of $H_0$ is $\mathbb{R}$, purely absolutely continuous, with infinite multiplicity \tagU.
\end{lemma}

\begin{proof}
On $\varphi(u)|n\rangle$ the operator $H_0$ acts as $D + \log n$, which is unitarily equivalent to $D$ through multiplication by $e^{-iu\log n}$. Hence $H_0 = \bigoplus_n (D + \log n)$ is a direct sum of copies of $D$, each essentially self-adjoint on $C_c^\infty(\mathbb{R})$, and $G$ implements all these equivalences at once.
\end{proof}

\subsection{A layered example}\label{sec:layered}

As an example we divide the scale axis into layers $m \in \mathbb{Z}$, with layer $m$ at scale $x \sim e^{m}$, attach the primes $p \leq e^{|m|}$ to layer $m$, and take the interaction:
\begin{equation}\label{eq:vent}
V_{\mathrm{layer}} = \sum_{m \in \mathbb{Z}} \sum_{p \leq e^{|m|}} w(m,p)\, \big( 1 - \Pi_{m,p} \big), \qquad w(m,p) = \Big( |m| + \log \frac{\log p}{\log 2} \Big)\, \frac{(p-1)\log p}{p^2}.
\end{equation}
Here the $\Pi_{m,p}$ are projections that tie layer $m$ to the mode $p$, in the spirit of the isometries of a MERA, and they are not specified further, because the results below do not depend on them.

An $\ell^1$ distance in the coordinates $(m, \log\log p)$ is combined in the weights with the Dwork weight of Eq.~\eqref{eq:primesum}. For fixed $p$ the weight grows linearly in $|m|$, whereas for fixed $m$ it tends to zero as $p \to \infty$, like $(|m| + \log\log p)(\log p)/p$, for instance from $w(1,2) = 0.173$ to $w(1, 10^9 + 7) = 9.1 \times 10^{-8}$. The total weight of layer $m$ grows like $m^2$, by Mertens's estimate $\sum_{p \leq y} (\log p)/p = \log y + O(1)$ \tagU.

Weights that grow with $|m|$ suggest confinement and a discrete spectrum, as for a Schr\"odinger operator with a confining potential. We show in Section~\ref{sec:nogo} that this does not happen.

\subsection{Three classes of interactions}\label{sec:classes}

\begin{definition}\label{def:classes}
Let $V$ be a symmetric operator defined on $\mathcal{D}_0$, and $H = H_0 + \lambda V$ with $\lambda \in \mathbb{R}$.
\begin{enumerate}
\item $V$ is \emph{scale-local and layered} if $(V\Psi)(u) = V_m \Psi(u)$ for $u$ in the layer $I_m = [m\ell, (m+1)\ell)$, with $\ell > 0$ and bounded self-adjoint operators $V_m$ on $\F$.
\item $V$ is \emph{bounded on an interval of scales} if there are a bounded interval $I$ and a constant $C_I$ with $\|V\Psi\| \leq C_I \|\Psi\|$ for every $\Psi \in \mathcal{D}_0$ that vanishes outside $I$. The condition is one of boundedness and not of range: it does not restrict how far $V$ couples different scales.
\item $V$ is \emph{dilation invariant} if it is bounded and commutes with $e^{-itD} \otimes 1$ for every $t \in \mathbb{R}$.
\end{enumerate}
\end{definition}

If each term of Eq.~\eqref{eq:vent} acts in its own layer as $w(m,p)(1 - \Pi_{m,p})$ on $\F$, the interaction belongs to the first class with $V_m = \sum_{p \leq e^{|m|}} w(m,p)(1 - \Pi_{m,p})$, and the operators $V_m$ are bounded, although their norms can grow like $m^2$. If the projections also couple neighbouring layers (as the isometries of a MERA do), the second class applies, because each term is bounded and only finitely many terms act on the functions supported in a bounded set of layers, while the third class is that of an exact covariance under dilations, as in the continuum limit of entanglement renormalization \cite{haegeman}.

\subsection{No-go results}\label{sec:nogo}

\begin{proposition}[Scale-local interactions]\label{prop:local}
Let $V$ be scale-local and layered. Then $H = H_0 + \lambda V$ is essentially self-adjoint on $\mathcal{D}_0$, and its closure $\bar{H}$ is unitarily equivalent to $D \otimes 1_{\F}$. The spectrum of $\bar{H}$ is $\mathbb{R}$, purely absolutely continuous, with infinite multiplicity. $\bar{H}$ has no eigenvalue and no compact resolvent, whatever $\lambda$ and the operators $V_m$, and in particular whatever the growth of $\|V_m\|$ with $|m|$. Moreover $e^{icu}\, \bar{H}\, e^{-icu} = \bar{H} - c$ for every $c \in \mathbb{R}$ \tagU.
\end{proposition}

\begin{proof}
Each $A_m = \Hprim + \lambda V_m$ is self-adjoint on the domain of $\Hprim$ by the Kato--Rellich theorem \cite{kato}, since $\lambda V_m$ is bounded. For $u \in I_m$ with $m \geq 0$ we put:
\begin{equation}\label{eq:propagator}
U(u) = e^{-i(u - m\ell) A_m}\, e^{-i\ell A_{m-1}} \cdots e^{-i\ell A_0},
\end{equation}
and we define $U(u)$ for $u < 0$ by the analogous product of inverse factors, so that $U(0) = 1$. Each $U(u)$ is unitary and maps the domain of $\Hprim$ onto itself. For every vector $\xi$ the map $u \mapsto U(u)\xi$ is continuous, and for $\xi$ in the domain of $\Hprim$ it is differentiable off the layer edges, with $i\,\partial_u U(u)\xi = A(u) U(u)\xi$, where $A(u) = A_m$ on $I_m$. Let $W$ be the unitary operator of multiplication by $U(u)$ on $L^2(\mathbb{R}; \F)$, the propagator of $A(u)$ in the role of a time-dependent Hamiltonian with $u$ as time \cite{howland}.

For $\Phi = \varphi\,\xi$ with $\varphi \in C_c^\infty(\mathbb{R})$ and $\xi$ a finite combination of the vectors $|n\rangle$, the function $W\Phi$ is continuous, piecewise $C^1$ and takes values in the domain of $\Hprim$. By the product rule we obtain:
\begin{equation}\label{eq:gauge}
H W\Phi = -i\varphi'\, U\xi - \varphi\, A\, U\xi + (\Hprim + \lambda V)\, \varphi\, U\xi = W (D\Phi).
\end{equation}
The functions $\Phi$ of this form span a core $\mathcal{C}$ of $D \otimes 1$, so $W\mathcal{C}$ is a core of the self-adjoint operator $W (D \otimes 1) W^{-1}$, which agrees with $H$ on $W\mathcal{C}$ by Eq.~\eqref{eq:gauge}.

It remains to be shown that $W\mathcal{C}$ lies in the domain of the closure of $H$ on $\mathcal{D}_0$, and for this purpose we denote by $P_N$ the projection of $\F$ onto the span of the $|n\rangle$ with $n \leq N$. The function $P_N W\Phi$ has finitely many particles, and
\[
H (P_N W\Phi) - H(W\Phi) = -i\varphi' (P_N - 1) U\xi + \lambda \varphi\, [V, P_N]\, U\xi ,
\]
which tends to zero in $L^2$ because $P_N \to 1$ strongly and $V$ is bounded on the support of $\varphi$. By mollification of $P_N W\Phi$ in $u$, elements of $\mathcal{D}_0$ are obtained that converge to it in the graph norm of $H$. On functions with values in $P_N\F$ and support in a fixed compact set this norm is equivalent to the Sobolev norm $H^1$.

Hence the closure of $H$ on $\mathcal{D}_0$ extends $W (D \otimes 1) W^{-1}$. A symmetric operator that extends a self-adjoint operator coincides with it, which proves essential self-adjointness and $\bar{H} = W (D \otimes 1) W^{-1}$. The spectral statements follow because $D \otimes 1_\F$ has spectrum $\mathbb{R}$, purely absolutely continuous, with multiplicity $\dim \F = \infty$. Finally, multiplication by $e^{icu}$ maps $\mathcal{D}_0$ onto itself, commutes with $\Hprim$ and $V$, and conjugates $D$ into $D - c$.
\end{proof}

A second proof of the spectral part is given by the covariance in the last statement: the unitary groups $e^{-it\bar{H}}$ and $e^{icu}$ satisfy the Weyl relations, so by the Stone--von Neumann theorem \cite{vonneumann31} $\bar{H}$ is unitarily equivalent to a direct sum of copies of $D$. The same conclusion holds (with the propagator of Howland \cite{howland}) for any scale-local $V(u)$ that is strongly continuous and locally bounded. Shifting the energy by $c$ is a gauge transformation, and an interaction that acts pointwise in the scale variable cannot produce a discrete spectrum.

\begin{proposition}[Interactions bounded on an interval of scales]\label{prop:finite}
Let $V$ be bounded on an interval of scales, with interval $I$ and constant $C_I$, let $\varphi \in C_c^\infty(I)$ with $\|\varphi\| = 1$, and put $K = \|\varphi'\| + |\lambda| C_I$. For every self-adjoint extension $\bar{H}$ of $H_0 + \lambda V$ on $\mathcal{D}_0$ and every $c \in \mathbb{R}$, the spectral projection of $\bar{H}$ for $[c - 2K, c + 2K]$ has infinite rank. Hence the essential spectrum of $\bar{H}$ meets every closed interval of length $4K$, and $\bar{H}$ has no compact resolvent \tagU.
\end{proposition}

\begin{proof}
For each prime $q$ we put $\psi_q(u) = \varphi(u)\, e^{-iu(\log q - c)}\, |q\rangle$. These vectors lie in $\mathcal{D}_0$, vanish outside $I$ and are orthonormal. Since $(D + \log q - c)\big(\varphi\, e^{-iu(\log q - c)}\big) = -i\varphi'\, e^{-iu(\log q - c)}$, we find $\|(\bar{H} - c)\psi_q\| \leq \|\varphi'\| + |\lambda| C_I = K$. For the spectral projection $E$ of $\bar{H}$ for $[c - 2K, c + 2K]$ we then have $\|(1 - E)\psi_q\|^2 \leq \|(\bar{H} - c)\psi_q\|^2 / (2K)^2 \leq 1/4$, so that $\langle \psi_q, E\psi_q \rangle \geq 3/4$ for every $q$. For an orthonormal family $\sum_q \langle \psi_q, E \psi_q \rangle \leq \mathrm{Tr}\, E$, so $E$ has infinite rank. A spectral projection of infinite rank for a bounded interval implies essential spectrum in that interval.
\end{proof}

Only functions supported in $I$ are used in the proof, and the same conclusion therefore holds on a ring and on a bounded range of scales with any self-adjoint boundary condition: with the infinite-dimensional fibre $\F$, an interaction that is bounded on some range of scales never makes the spectrum discrete.

\begin{proposition}[Dilation-invariant interactions]\label{prop:invariant}
Let $V$ be dilation invariant. Then $\bar{H} = H_0 + \lambda V$, self-adjoint on the domain of $H_0$, has no eigenvalue of finite multiplicity, and its spectrum is not discrete \tagU.
\end{proposition}

\begin{proof}
$\bar{H}$ is self-adjoint by the Kato--Rellich theorem and commutes with the group $e^{-itD} \otimes 1$. If $\ker(\bar{H} - E)$ were finite-dimensional and nonzero, it would carry a strongly continuous unitary representation of $\mathbb{R}$, which on a finite-dimensional space has an eigenvector $\psi$ with $(e^{-itD} \otimes 1)\psi = e^{-it\kappa}\psi$ for all $t$. Then $\psi$ would be an eigenvector of $D \otimes 1$, which has none.
\end{proof}

\begin{proposition}[Rings]\label{prop:ring}
Let the scale variable run over a circle of length $L = J\ell$, let $V$ be scale-local and layered on its $J$ layers, and let $\bar{H}$ be the closure of $H_0 + \lambda V$ on smooth periodic finite-particle functions. Then the following holds \tagU.
\begin{enumerate}
\item $e^{-2\pi i u/L}\, \bar{H}\, e^{2\pi i u/L} = \bar{H} + 2\pi/L$, so the spectrum of $\bar{H}$, with multiplicities, is invariant under translation by $2\pi/L$.
\item $E$ is an eigenvalue of $\bar{H}$ if and only if $e^{-iEL}$ is an eigenvalue of the monodromy $M = U(L)$ of Eq.~\eqref{eq:propagator}, with the same multiplicity. If $\F$ is replaced by an $r$-dimensional space, as in a numerical truncation, the spectrum consists of the $r$ ladders $(\theta_j + 2\pi k)/L$, $k \in \mathbb{Z}$, where $e^{-i\theta_j}$ are the eigenvalues of $M$, and every half-open interval of length $2\pi/L$ contains exactly $r$ eigenvalues.
\item No such $\bar{H}$ has the ordinates of the zeros of $\zeta$, with multiplicity, as its spectrum.
\end{enumerate}
\end{proposition}

\begin{proof}
Part~1 follows as the covariance in Proposition~\ref{prop:local}, since $e^{2\pi i u/L}$ is a smooth periodic function. For part~2, an eigenvector solves $\partial_u \Psi = i(E - A(u))\Psi$ off the layer edges and is continuous, so $\Psi(u) = e^{iEu} U(u) \Psi(0)$, and periodicity requires $e^{iEL} M \Psi(0) = \Psi(0)$. Conversely every eigenvector of $M$ with eigenvalue $e^{-iEL}$ gives such a $\Psi$. In finite dimension the gauge transformation of Proposition~\ref{prop:local} maps $\bar{H}$ to $D$ on $[0, L]$ with the boundary condition $\Phi(L) = M^{-1}\Phi(0)$, whose spectrum is the set of ladders. For part~3 we suppose that the set of ordinates is invariant under translation by some $c > 0$. Then every interval $[T, T + c)$ contains the same finite number of ordinates, and $N(T)$ grows at most linearly in $T$, whereas $N(T) = (T/2\pi)\log(T/2\pi) - T/2\pi + O(\log T)$ \cite{titchmarsh}.
\end{proof}

In the free case $V = 0$ the monodromy is $e^{-iL\Hprim}$, and the spectrum $\{\log n + 2\pi k/L\}$ is then dense in $\mathbb{R}$, because the gaps of $\log n$ modulo $2\pi/L$ shrink to zero (for $L = 1$ the ladders are spaced by $2\pi$).

\begin{remark}[Relatively compact interactions]\label{rem:weyl}
If $V$ is relatively compact with respect to $H_0$, for instance compact, we obtain from Weyl's theorem $\sigma_{\mathrm{ess}}(H_0 + \lambda V) = \sigma_{\mathrm{ess}}(H_0) = \mathbb{R}$ \cite{reedsimon} \tagU, so that small interactions in this sense cannot discretize the spectrum either.
\end{remark}

\begin{remark}[Physical reading]\label{rem:physical}
The four propositions have one origin. The operator $D + \Hprim$ is of first order in $u$, and with an interaction that does not depend on the momentum $\xi$ conjugate to $u$ the classical flow has $\dot{u} = \partial H / \partial \xi = 1$. Every state moves along the scale axis at unit speed, and a potential in $u$ only adds a phase along the way. For this reason the weights of Eq.~\eqref{eq:vent} cannot confine, however fast they grow, and the analogy with a Schr\"odinger operator with a confining potential fails.

An operator on the Fock--dilation space that escapes Propositions~\ref{prop:local} to~\ref{prop:ring} has to couple different scales, and on every bounded range of scales it has to be unbounded in the primon modes, so that the states $\varphi(u) e^{-iu\log q}|q\rangle$ of Proposition~\ref{prop:finite} acquire an energy that grows with $q$. The operators of Connes, Consani and Moscovici avoid the Fock fibre altogether. They act on scalar functions on a bounded range of scales, where the scaling operator has a discrete spectrum, and add a rank-one perturbation, which is non-local \cite{ccm25}.
\end{remark}

The status of the statements of the two appendices is summarized in Table~\ref{tab:audit}.

\begin{table}[H]
\centering
\caption{Status of the statements of the appendices.}\label{tab:audit}
\begin{tabular}{>{\raggedright\arraybackslash}p{8.0cm}>{\raggedright\arraybackslash}p{2.2cm}>{\raggedright\arraybackslash}p{4.1cm}}
\toprule
\textbf{Statement} & \textbf{Status} & \textbf{Where} \\
\midrule
Fock space, $\Hprim$, $\mathrm{Tr}\, e^{-\beta \Hprim} = \zeta(\beta)$ for $\mathrm{Re}\,\beta > 1$ & \tagU & \cite{julia,spector}, Sec.~\ref{sec:freeprimons} \\
Gibbs state: independent geometric occupations, means $1/(p^\beta - 1)$ & \tagU & Eq.~\eqref{eq:primongibbs} \\
$d_p = P(k_p = 1)$ at $\beta = 1$, with no known explanation & \tagU & Eq.~\eqref{eq:dwork} \\
Direct-sum rule, sum bound, pressure and its convexity, wire value, product inequality & \tagC & \cite[Secs.~4, 7]{openaiERH} \\
Free energy and Gibbs weights for direct sums, Bose entropy and Bose--Einstein optimum of the wire, Bose measure as occupation variance & \tagU & Secs.~\ref{sec:directsums}, \ref{sec:wire}, \ref{sec:bosemeasure} \\
Modular generator of a primon Gibbs state: eigenvalues $\beta \log(m/n)$ & \tagU & Remark~\ref{rem:routes} \\
Spectrum of $H_0$ & \tagU & Lemma~\ref{lem:H0} \\
Scale-local $V$: spectrum $\mathbb{R}$, absolutely continuous & \tagU & Prop.~\ref{prop:local} \\
$V$ bounded on an interval of scales: essential spectrum in every interval of length $4K$ & \tagU & Prop.~\ref{prop:finite} \\
Dilation-invariant $V$: no eigenvalue of finite multiplicity & \tagU & Prop.~\ref{prop:invariant} \\
Ring: spectrum periodic with period $2\pi/L$ & \tagU & Prop.~\ref{prop:ring} \\
Layered example: weights decaying in $p$, total weight of a layer growing like $m^2$ & \tagU & Sec.~\ref{sec:layered} \\
\bottomrule
\end{tabular}
\end{table}

\end{document}